\documentclass[reprint,amsmath,amssymb,aps,floatfix,superscriptaddress]{revtex4-2}
\usepackage[T1]{fontenc}
\usepackage{acro}
\usepackage[utf8]{inputenc}
\usepackage{lmodern,microtype,bm,graphicx,booktabs,array,multirow}
\usepackage{amsmath,amssymb,amsthm}
\usepackage{nicematrix}
\usepackage[dvipsnames]{xcolor}
\usepackage{,enumitem,placeins,tikz}
\usepackage[most]{tcolorbox}
\usepackage[colorlinks=true,linkcolor=blue!45!black,citecolor=blue!45!black,urlcolor=blue!45!black]{hyperref}
\usepackage[capitalise]{cleveref}
\usepackage{tikz}
\usetikzlibrary{arrows.meta,calc,fit,positioning,shapes.geometric}
\usepackage{tikz}
\usetikzlibrary{quantikz2}
\usepackage{stmaryrd} 
\usepackage{ulem}

\hypersetup{pdftitle={Logical IQP circuits with in-place entangling gates on a neutral atom quantum processor},pdfauthor={Infleqtion and JPMorganChase collaboration}}
\setlist{nosep,leftmargin=*}

\newcommand{\CZ}{\mathrm{CZ}}
\newcommand{\CCZ}{\mathrm{CCZ}}

\newcommand{\code}{\llbracket8,3,2\rrbracket}
\newcommand{\placeholder}[2]{\begin{tcolorbox}[width=\textwidth,colback=black!2,colframe=black!30,boxrule=0.4pt,arc=0pt,height=#1,valign=center,fontupper=\small\sffamily]\centering #2\end{tcolorbox}}

\DeclareAcronym{iqp}{
  short = IQP,
  long  = instantaneous quantum polynomial-time
}
\DeclareAcronym{mcr}{
  short = MCR,
  long  = mid-circuit rearrangement
}

\DeclareAcronym{qubo}{
  short = QUBO,
  long  = quadratic unconstrained binary optimization
}
\DeclareAcronym{lp}{
  short = LP,
  long  = linear program
}
\DeclareAcronym{qaoa}{
  short = QAOA,
  long  = quantum approximate optimization algorithm
}

\DeclareAcronym{nlxeb}{
  short = NL-XEB,
  long  = normalized linear cross-entropy benchmarking
}

\DeclareAcronym{css}{
  short = CSS,
  long  = Calderbank-Shor-Steane
}

\DeclareAcronym{qec}{
  short = QEC,
  long  = quantum error-correcting
}

\DeclareAcronym{dcz}{
  short = HGS,
  long  = 30 logical-qubit degree-3 hypergraph state
}
\DeclareAcronym{naqp}{
    short = NAQP,
    long = neutral atom quantum processor
}

\usepackage{xcolor}

\begin{document}

\title{Logical IQP circuits with in-place entangling gates\texorpdfstring{\\}{ }
on a neutral atom quantum processor}

\author{Daniel C. Cole} \affiliation{Infleqtion, Boulder, CO 80301, USA}
\author{Ely Novakoski} \affiliation{Infleqtion, Boulder, CO 80301, USA}
\author{Rich Rines} \affiliation{Infleqtion, Chicago, IL 60606, USA}
\author{Bharath Thotakura} \affiliation{Infleqtion, Chicago, IL 60606, USA}

\author{Anuj Apte} \affiliation{Global Technology Applied Research, JPMorganChase, New York, NY 10001, USA}
\author{Kevin Kuper} \affiliation{Infleqtion, Boulder, CO 80301, USA}
\author{Kevin Loeffler} \affiliation{Infleqtion, Boulder, CO 80301, USA}
\author{David Mason} \affiliation{Infleqtion, Boulder, CO 80301, USA}
\author{Peter Mitchell} \affiliation{Infleqtion, Boulder, CO 80301, USA}
\author{Teague Tomesh} \affiliation{Infleqtion, Chicago, IL 60606, USA}
\author{Ilya Vinogradov} \affiliation{Infleqtion, Boulder, CO 80301, USA}

\author{Cameron Barker} \affiliation{Infleqtion, Kidlington, Oxfordshire OX5 1GN, UK}
\author{Caitlin Carnahan} \affiliation{Infleqtion, Chicago, IL 60606, USA}
\author{Junxin Chen} \affiliation{Infleqtion, Boulder, CO 80301, USA}
\author{David Curie} \affiliation{Infleqtion, Boulder, CO 80301, USA}
\author{Ryan Jones} \affiliation{Infleqtion, Boulder, CO 80301, USA}
\author{Ben Hall} \affiliation{Infleqtion, Chicago, IL 60606, USA}
\author{Stephanie Lee} \affiliation{Infleqtion, Chicago, IL 60606, USA}
\author{Nate Mackintosh} \affiliation{Infleqtion, Boulder, CO 80301, USA}
\author{Sivaprasad Omanakuttan} \affiliation{Global Technology Applied Research, JPMorganChase, New York, NY 10001, USA}
\author{Michael A. Perlin} \affiliation{Global Technology Applied Research, JPMorganChase, New York, NY 10001, USA}
\author{Alexander G. Radnaev} \affiliation{Infleqtion, Boulder, CO 80301, USA}
\author{Mark Saffman} \affiliation{Infleqtion, Madison, WI 53703, USA}
\author{Abraham Scott} \affiliation{Infleqtion, Madison, WI 53703, USA}
\author{Matthew Steinberg} \affiliation{Global Technology Applied Research, JPMorganChase, New York, NY 10001, USA}
\author{Joseph Sullivan} \affiliation{Global Technology Applied Research, JPMorganChase, New York, NY 10001, USA}
\author{Behnam Tonekaboni} \affiliation{Infleqtion, Melbourne, VIC 3053, Australia}
\author{Atithi Acharya} \affiliation{Global Technology Applied Research, JPMorganChase, New York, NY 10001, USA}
\author{Yue Sun} \affiliation{Global Technology Applied Research, JPMorganChase, New York, NY 10001, USA}
\author{Rudy Raymond} \affiliation{Global Technology Applied Research, JPMorganChase, New York, NY 10001, USA}
\author{Supakorn Mudchanatongsuk} \affiliation{Quantitative Trading \& Research, JPMorganChase, New York, NY 10017, USA}
\author{Shaodong Jiang} \affiliation{Quantitative Trading \& Research, JPMorganChase, New York, NY 10017, USA}
\author{Ravi Shankar Vemuri} \affiliation{Quantitative Trading \& Research, JPMorganChase, New York, NY 10017, USA}

\author{Ruslan Shaydulin} \affiliation{Global Technology Applied Research, JPMorganChase, New York, NY 10001, USA}
\author{Pranav Gokhale} \affiliation{Infleqtion, Chicago, IL 60606, USA}

\date{\today}

\begin{abstract}
Reconfigurable neutral atom arrays offer a path to universal quantum computation with modest physical-qubit overhead. Useful implementations must control the cost of entangling gates, qubit transport, and, where error detection and postselection are included, rejected measurements. We report on \ac{iqp} circuit sampling experiments on Infleqtion's Sqale neutral atom processor that use 30 logical qubits encoded in 80 physical qubits. In the first demonstration we execute a circuit that targets a 30 logical-qubit entangled hypergraph state with hyperedges involving up to three qubits (i.e. logical $\CCZ$ gates). This experiment leverages the processor's in-place entangling gates, enabled by individual optical addressing, to develop a hardware-efficient realization of the circuit containing only one array reconfiguration moment. By postselecting away detected errors, the proportion of accepted shots that lie in the circuit's uniform ideal support is increased 2,262$\times$, at the cost of a commensurate increase in shot overhead. We characterize the full processor results with a maximum-likelihood estimate of 20.5\% normalized linear cross-entropy benchmark fidelity. In the second demonstration, we invoke the ``train classical, deploy quantum'' paradigm to train an \Ac{iqp} circuit ansatz to optimize a \ac{qubo} objective applicable to pooling residential mortgages into low-risk securities, which we then sample on the quantum processor. Again leveraging in-place entangling gates, we sample a solution achieving 89.7\% of the maximum payoff on a synthetic nine-mortgage problem.  Both experiments extract a signal that overcomes the postselection costs of atom loss and stabilizer verification compounded over ten code blocks. We further explore the value of combining atom loss detection with stabilizer information to correct loss events, demonstrating a $12\times$ increase in the number of samples obtained in the hypergraph circuit's ideal support and a 69\% increase in the number of constraint-satisfying mortgage pooling solutions, albeit at the cost of reduced fidelity within the set of accepted samples. Our results illustrate the value of deep co-design between quantum applications, logical circuit constructions, and optimized compilation to underlying physical hardware.
\end{abstract}

\maketitle

\section{Introduction}
\begin{figure*}[th]
\IfFileExists{figures/Full_2CZ_Gates_Moves_V1.pdf}{\includegraphics[width=\textwidth]{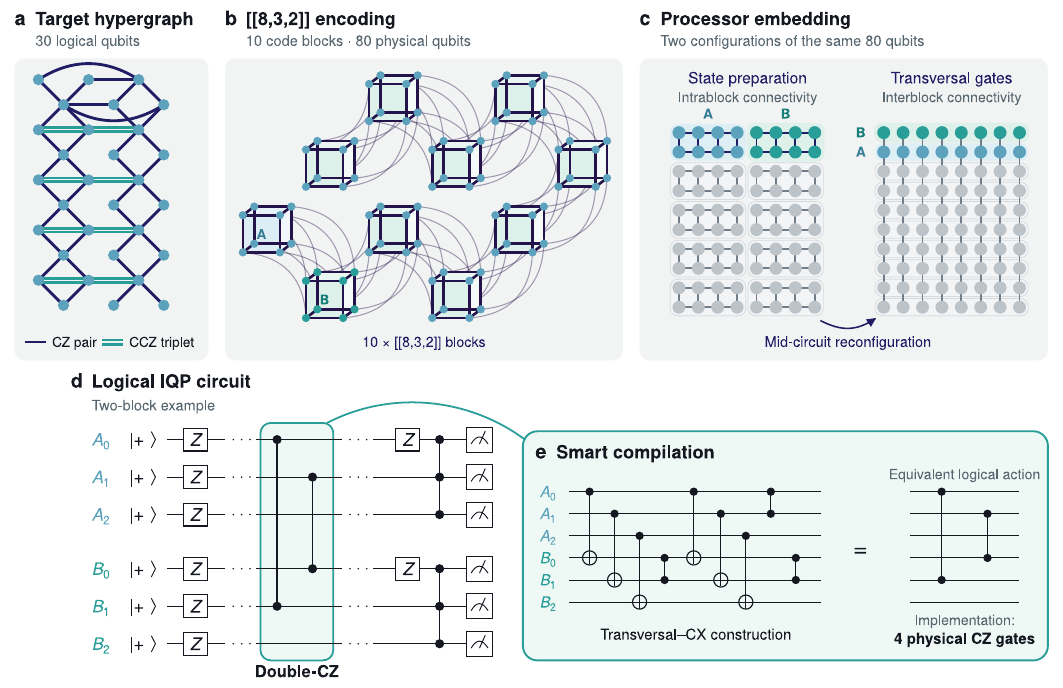}}{\placeholder{2.2in}{Full motion/gate summary}}
\caption{Demonstration of 30 entangled logical qubits. Our experiments on the Sqale neutral atom processor yield a maximum-likelihood estimate of 20.5\% NL-XEB fidelity for sampling from the ideal output of the target circuit. (a) Depiction of the target 30-vertex logical-hypergraph state. The state is chosen to have relatively narrow support ($2^{18}$ of $2^{30}$) in its ideal wavefunction. (b) Depiction of the 80 underlying physical qubits, divided into 10 blocks of the [[8, 3, 2]] code. (c) This requisite physical connectivity is achieved via mid-circuit atom reconfiguration. After $\ket{+++}$ logical initialization of each block in a $2\times4$ rectangle, each block is reconfigured into a $1\times8$ row, to enable inter-block entanglement. (d) We entangle across blocks with a ``double CZ'' logical gate. (e) The double CZ requires only four physical entangling gates---half of the eight entangling gates needed for the transversal-CX operation and one quarter of the required 16 for equivalent logical action through straightforward compilation. This is achieved by expanding the two transversal-CX operations and canceling out pairs of physical entangling gates.}
\label{fig:pictorial_abstract}
\end{figure*}

Quantum computers promise to solve problems beyond the practical reach of classical computation. The path to that promise will likely require larger processors, higher-fidelity operations, and error suppression through \ac{qec} codes. By exploiting the architectural flexibility of neutral atom quantum processors, several recent proposals have substantially reduced projected resource requirements for fault-tolerant execution of a range of computational tasks, although realizing these proposals at greater scale still requires substantial advances in integrated hardware capabilities \cite{campbell2026resource, xu2024constant, zhou2025resource, cain2026shor}. 

Meanwhile, near-term algorithms provide an opportunity to explore the benefits of logical encoding, error detection, and recovery on existing processors. Careful co-design of algorithms, quantum codes, and hardware can make application-driven experiments possible before the full capabilities of large-scale fault-tolerant computation are available. A central task is therefore to identify algorithms that combine scientific and application relevance with logically encoded operations accessible on emerging quantum processors.

\Ac{iqp} circuits are a promising testbed for this approach. In their standard form, these circuits consist of diagonal gates acting on qubits initialized and read out in the $X$-basis. Under appropriate complexity assumptions, families of IQP circuits generate samples from output distributions that cannot be sampled efficiently on a classical computer~\cite{bremner2011classical,bremner2016average}. This makes IQP circuits scientifically compelling targets for near-term quantum processors. At the same time, certain expectation values can be evaluated efficiently using classical methods, enabling circuit training on a classical computer prior to execution on quantum hardware~\cite{recio2025iqpopt}. While alternative variational algorithms require iteration between quantum sampling and classical optimization routines, offline training of \Ac{iqp} circuits enables single-pass data collection, dramatically reducing runtime and improving feasibility on near-term machines. Finally, the diagonal gate structure of \ac{iqp} circuits aligns naturally with the logical operations supported by certain \ac{qec} codes, allowing encoded implementations without requiring a universal logical gate set. 

The $\code$ error-detecting code ~\cite{campbell2016smallest,honciuc2024implementing,wu2026universalweaklyfaulttolerantquantum} offers an appealing $3/8$ encoding rate and supports logical phase gates within each block through physical single-qubit rotations, nicely matching the requirements of \ac{iqp} circuits. Capitalizing on this observation, logical \ac{iqp} circuits on this code have been demonstrated in a reconfigurable neutral atom array~\cite{bluvstein2024logical}. Here, we extend this line of exploration with two distinct targets. First, we design circuits to generate a \ac{dcz}, evaluating success using \ac{nlxeb} fidelity. Second, we develop a proof of principle \ac{qubo} addressing a practical objective: the securitization of residential mortgages. We then classically train an \ac{iqp} circuit and solve the problem by collecting samples on a quantum computer. 

These experiments are performed on Infleqtion's Sqale \ac{naqp} \cite{radnaev2024universal, chung2025faulttolerant, rines2025demonstration} on which individually addressed physical CZ gates are performed in-place, with collective atom motion used to change interblock connectivity. With this in mind, our circuits are co-developed with the application to minimize mid-circuit reconfiguration of the qubit array, which otherwise tends to be one of the most time-consuming operations on a \ac{naqp}. We also leverage the $\code$ encoding and our ability to detect atom loss on this system to optionally recover the logical value of certain incomplete samples in post-processing. This loss correction reduces the total number of raw attempts needed to identify bitstrings that meet solution criteria, at the cost of reduced fidelity within the set of accepted samples. 

The remainder of this paper is organized as follows. \Cref{sec: implementation} specifies the family of IQP circuits targeted, detailing the encoding and identifying the logical gateset available for constructing IQP ansätze. We also touch on the hardware which enables these implementations. \Cref{sec:experiment} surveys \ac{dcz} generation. \Cref{sec:application} outlines the mortgage securitization problem, the classical training of the quantum circuit solving the associated \ac{qubo}, and the experimental results from that circuit. We conclude with a discussion in \cref{sec:discussion}. 

\section{Processor, encoding, and circuit construction}
\label{sec: implementation}
\subsection{IQP Structure}
\label{sec:iqpstructure}
An \ac{iqp} circuit on $\ell$ qubits produces samples from a quantum state of the form $H^{\otimes \ell} D_\theta |+\rangle^{\otimes \ell}$ where 

\begin{equation}
\label{eqn: iqp}
D_\theta=\exp\!\left(i\sum_{S}\theta_S Z^S\right),\qquad
Z^S=\prod_{j\in S}Z_j.
\end{equation}
That is, $D_\theta$ is a product of potentially multi-qubit $Z$-basis rotations with a continuously parameterized set of angles $\{\theta_{S}\}$. Iterations are over subsets $S$ of the $\ell$ qubits. As a result of the shared eigenbasis, elements of $D_\theta$ mutually commute, rendering the time-ordering within that phase of the circuit unimportant, hence \textit{instantaneous}. Despite their simple form, sampling from \ac{iqp} circuits is still widely believed to be a classically hard task ~\cite{leontica2024exploring}, though sampling difficulty can vary significantly with circuit structure ~\cite{maslov2024fast, hangleiter2025fault}. 

The choice of interaction terms and angles in \(D_\theta\) allows the output distribution to be tailored to a computational objective. Although these operations change only the phases of computational-basis amplitudes, interference under the final Hadamards converts those phases into nonuniform sampling probabilities. In our mortgage-pooling demonstration, we exploit this freedom to favor low-cost solutions by optimizing the expected value of the associated cost Hamiltonian. The \ac{iqp} structure permits efficient classical estimation of the expectation values needed for this optimization~\cite{recio2025iqpopt}; we defer details of the training procedure to \cref{sec:application}.

In this work circuits are implemented at the logical level, so they are optimized over the efficient logical gateset of the chosen $\code$ code. Concretely we restrict optimization to discrete, degree-three \ac{iqp} circuits with action $D_\theta$ that obeys a form $D_f$

\begin{equation}
D_f\ket{z}=(-1)^{f(z)}\ket{z},
\end{equation}
for computational basis states $\ket{z}$, where $f$ is a Boolean polynomial of degree at most three. Linear, quadratic, and cubic monomials correspond to $Z$, $\CZ$, and $\CCZ$ gates, respectively.

Some of our circuits also feature CNOTs to augment connectivity between logical qubits. Because CNOTs are not diagonal in the computational basis, they would traditionally be excluded from the diagonal phase of the circuit. However, the conjugation of any of the diagonal gates by CNOTs effectively permutes the phases along the gate diagonal without changing the eigenbasis of the conjugated gate. Using this fact, mid-circuit CNOTs may be propagated through the circuit up to the initial $|+\rangle^{\otimes \ell}$ state where they have trivial action. Likewise, the gates may be propagated to the end of a circuit, where their action can be addressed virtually as a classical correction on the output bitstrings. In either case, the phase permutation from CNOT conjugation usefully alters the connectivity of a code-native logical gateset.

\subsection{The $\code$ code and in-block Gates}
\label{sec:Encoding and measured checks}
\label{sec:code details}
We follow the definition of the $\code$ code in Sec. III.C of Ref.~\cite{wu2026universalweaklyfaulttolerantquantum}, also described in Refs.~\cite{kubica2015unfolding, campbell2016smallest, honciuc2024implementing},
which has stabilizer generators
\begin{align}
S_X &= X_0X_1X_2X_3X_4X_5X_6X_7,\\
S_{Z,0} &= Z_0Z_1Z_2Z_3Z_4Z_5Z_6Z_7,\\
S_{Z,1} &= Z_0Z_1Z_2Z_3,\\
S_{Z,2} &= Z_0Z_1Z_4Z_5,\\
S_{Z,3} &= Z_0Z_2Z_4Z_6,
\end{align}
and logical Pauli operators
\begin{align}
\label{eq: logical ops_0}
\bar X_0 &= X_0X_1X_2X_3,
& \bar Z_0 &= Z_0Z_4,\\
\bar X_1 &= X_0X_1X_4X_5,
& \bar Z_1 &= Z_0Z_2,\\
\bar X_2 &= X_0X_2X_4X_6,
& \bar Z_2 &= Z_0Z_1.
\label{eq: logical ops_2}
\end{align}
The minimum-weight logical ($\overline{Z}$) operators have weight two, limiting the code to distance $d=2$ and limiting usage to detection, not correction, of single, unlocated $Z$-type errors. Throughout, an overbar denotes an operation on the encoded logical data.

One appealing property of this code is that it possesses in-block logical CZ and CCZ gates implemented by single-qubit physical gates (these CZ and CCZ are transversal; see Appendix~\ref{app:smallest_colorcode_details}).
The three logical CZ gates are
\begin{align}
\overline{\operatorname{CZ}}_{01}
  &=S_0^\dagger S_2 S_4 S_6^\dagger,\\
\overline{\operatorname{CZ}}_{02}
  &=S_0^\dagger S_1 S_4 S_5^\dagger,\\
\overline{\operatorname{CZ}}_{12}
  &=S_0^\dagger S_1 S_2 S_3^\dagger,
\end{align}
where $S=\operatorname{diag}(1,i)$, and the logical CCZ gate is
\begin{align}
  \overline{\operatorname{CCZ}}_{012}
  = T_0T_1^\dagger T_2^\dagger T_3
    T_4^\dagger T_5T_6T_7^\dagger
\end{align}
where $T=\operatorname{diag}(1,e^{i\pi/4})$. Finally, the code permits automorphic CNOT gates, meaning we can perform in-block CNOTs via physical qubit permutation or virtually via relabeling. None of the gates listed so far extend entanglement outside of a single code block. We next turn to gates between distinct blocks, i.e. \textit{inter}block gates, which are required to create states that aren't trivially simulable by separation. 

\subsection{Interblock Gates and the double-CZ Primitive}
Interblock logical operations are required to spread correlations beyond the logical qubit blocks. As a \ac{css} code, the $\code$ code permits a transversal CNOT gate between blocks,

\begin{equation}
\prod_{j=0}^{7}\text{CX}_{A_jB_j}
=\prod_{j'=0}^2\overline{\text{CX}}_{A_{j'}B_{j'}}
\end{equation}
where $A$ and $B$ label the two blocks, and subscripts indicate the physical or logical qubit index for the physical $\text{CX}$ and logical $\overline{\text{CX}}$ gates, respectively.

We identify another transversal interblock logical primitive that implements $\overline{\CZ}_{A_iB_j}\overline{\CZ}_{A_jB_i}$, which we refer to as a double-CZ gate. This primitive efficiently implements interblock logic with four physical entangling gates. For example, four CZs pairing physical sites $j \in [0,1,2,3]$ across code blocks implements
\begin{equation}
\prod_{j=0}^{3}\CZ_{A_jB_j}
=\overline{\CZ}_{A_1B_2}\,\overline{\CZ}_{A_2B_1}
\end{equation}
on the full two-block codespace. This operation is equivalent to a set of nine logical two-qubit gates, shown in Fig.~1(e), whose implementation requires sixteen physical two-qubit gates;
compiling the complete operation results in a fourfold reduction for the same logical action on the codespace. We discuss this reduction and the other two logically distinct variants in Appendix \ref{app:gate}. 

\subsection{Logical State Preparation, Readout, and Postselection}\label{sec:ps_policy}
\begin{figure}[ht]
\centering
\includegraphics[width=.4\textwidth]{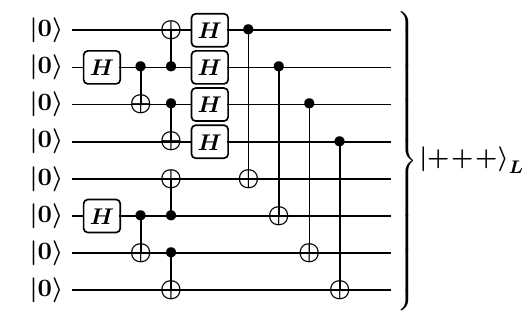}
\caption{
Circuit to prepare the logical $\ket{+\!+\!+}_L$ state in a single $\code$ code block~\cite{wu2026universalweaklyfaulttolerantquantum}. This construction is implemented on a $2\times4$ atom array with in-place entangling gates. This circuit is not entirely fault tolerant: A small set of single-qubit Pauli errors will result in the preparation of an incorrect logical state.}
\label{fig:prep-circuit}
\end{figure}

The encoding circuit in \cref{fig:prep-circuit} prepares eight physical qubits directly into the logical $\ket{+++}_L$ using ten physical entangling gates. With those eight physical qubits arranged into a $2\times4$ array, all of the required entangling gates can be placed on nearest neighbor pairs in the array. This circuit is not fault tolerant; in particular, a small set of single-qubit Pauli errors result in the preparation of the logical $\ket{-\!+\!+}_L$ state without detection.

Circuits conclude with physical X-basis measurements, i.e. a physical Hadamard followed by a $Z$-basis measurement on each physical qubit. Logical $\overline{X}$ outcomes can be reconstructed from products of single-atom measurements according to \crefrange{eq: logical ops_0}{eq: logical ops_2}. The form of \ac{iqp} circuits outlined in \cref{eqn: iqp} suggests a need for a logical $H$ gate that is notably absent from the $\code$ gateset, but this need can instead be met directly through physical operations, and remaining in the codespace during these terminal routines is not required. 

In addition to reconstructing logical values, the terminal $X$-basis measurements allow us to assess violations of the lone $X$-type stabilizer, $X^{\otimes8}$. This enables error detection during post-processing. Samples violating the parity condition implied by the $X$ stabilizer contain an error and can be postselected prior to analysis of higher-level metrics. The Z-type stabilizers are not accessible in this measurement basis.

In addition to distinguishing the two physical qubit states, readout can also identify atom loss. 
We define two different postselection policies based on how we handle samples with detected loss. 
Under the policy of \textit{strict} postselection, each block must contain all eight atoms and satisfy the even-parity check.
A complete measurement is accepted only if both conditions hold for all blocks, after which the physical outcomes are decoded into a logical string of three bits per block.

When several blocks are involved, requiring every block to retain all atoms can substantially reduce yield. We therefore also consider single-erasure \textit{recovered} postselection, which uses the known location of a missing atom to reconstruct its measurement outcome. For a patch with one missing outcome at site $r$, the even-parity constraint determines the missing bit as
\begin{equation}
y_r=\bigoplus_{j\ne r}y_j.
\label{eq:recovery}
\end{equation}
where ($y_j\in{0,1}$) denotes a physical X-basis measurement outcome. Under this policy, blocks with no loss still must pass the measured parity check, blocks with one loss are recovered and pass the stabilizer by construction, and blocks with multiple losses are rejected. As with strict postselection, every block must satisfy the corresponding acceptance criteria. This correction appeals exclusively to the code structure and not higher-level metrics like QUBO-energy that could bias better results.  

Single-erasure recovery increases acceptance at the cost of reduced error-detection capability. In a reconstructed block, the stabilizer parity is satisfied by construction, consuming the redundancy otherwise available to detect errors in the surviving outcomes. An additional error that flips one of the seven surviving X-basis measurement outcomes will therefore produce an incorrect decoded logical result. Moreover, reconstructing a terminal outcome does not restore interactions missed because an atom was lost earlier in the circuit; such loss can also alter the evolution of its interaction partners. These mechanisms create a tradeoff between accepted sample yield and conditional output quality. Increased yield may be particularly valuable in optimization tasks, where success depends on obtaining a high-quality candidate rather than reproducing an entire target distribution. In the following sections, we report output quality and sample yield under both policies.

\subsection{Physical implementation}
\label{sec:hardware}

All results in this work were produced using an upgraded version of the system described in Refs.~\cite{radnaev2024universal,rines2025demonstration}, configured to support ten $\code$ code blocks, for a total register of 30 logical (80 physical) qubits. 
Qubits are encoded in the ground-state hyperfine clock states of $^{133}\mathrm{Cs}$ atoms trapped in a square array of optical tweezers generated by a spatial light modulator (SLM).
In addition to a global microwave rotation gate ($GR_{\theta\phi}$), the processor supports single-qubit Z-rotations ($R_Z$) and nearest-neighbor controlled-Z (CZ) gates.
The physical Hadamards used for state preparation and readout are implemented using global microwave rotations, supplemented by site-specific \(R_Z\) gates where selective application is required. The diagonal logical \(Z\), CZ, and CCZ gates within each block require only physical \(R_Z\) operations.

Calibration and characterization of these gates has been described in detail in our prior work. Full characterization of each CZ connection was not performed alongside collection of the data described here, but representative measurements indicate 98.8 \% CZ fidelity conditioned on retention of both atoms. This postselected fidelity is explicitly the target of our gate calibration cost function, which aims to maximize performance in retention-postselected circuit runs.

Importantly, CZ gates are locally addressable to qubits \textit{in-place} within the storage array.  
This differs from zoned architectures \cite{bluvstein2024logical}, in which atoms must be transported to designated regions for entangling operations.
In-place entanglement allows atoms to remain at their storage sites as long as their arrangement supports the required gate connectivity. 
When new connectivity is needed, a secondary mobile optical tweezer system enables \ac{mcr} of the atoms.
The mobile tweezers are generated by a pair of crossed AODs, allowing for multiple atoms to be transported in parallel, subject to constraints imposed by the devices, see Appendix \ref{app:mcr}.
In the \ac{dcz} experiment, we rearrange qubits from a tiling of $2\times4$ blocks required for logical state preparation to a tiling of $1\times8$ blocks required for interblock connectivity. Defining a single \textit{movement} as the sequence of atom handoff to the mobile tweezers, the one- or two-dimensional transport between  static sites, and the atom hand-back at the destination, the reconfiguration for the thirty-logical-qubit hypergraph circuit is implemented as a series of 3 movements (see \cref{fig:motion_illustration}). Further details on atom transport and system performance are found in Appendix \ref{app:mcr}. Despite a similar circuit structure, the mortgage pooling circuits do not require reconfiguration because inter-block CNOTs may be efficiently implemented in post-processing when propagated to the end of the circuit.

\section{An interblock entangling circuit on 30 logical qubits}

\label{sec:experiment}
The \ac{dcz} experiment tests whether an interblock entangling circuit can produce samples that retain the structure of an ideal distribution over 30 logical qubits. Unlike the mortgage-pooling experiment considered in the following section, this experiment uses a fixed target circuit without the need for classical training.

\begin{figure}[h]
\centering
\includegraphics[width=.3\textwidth]{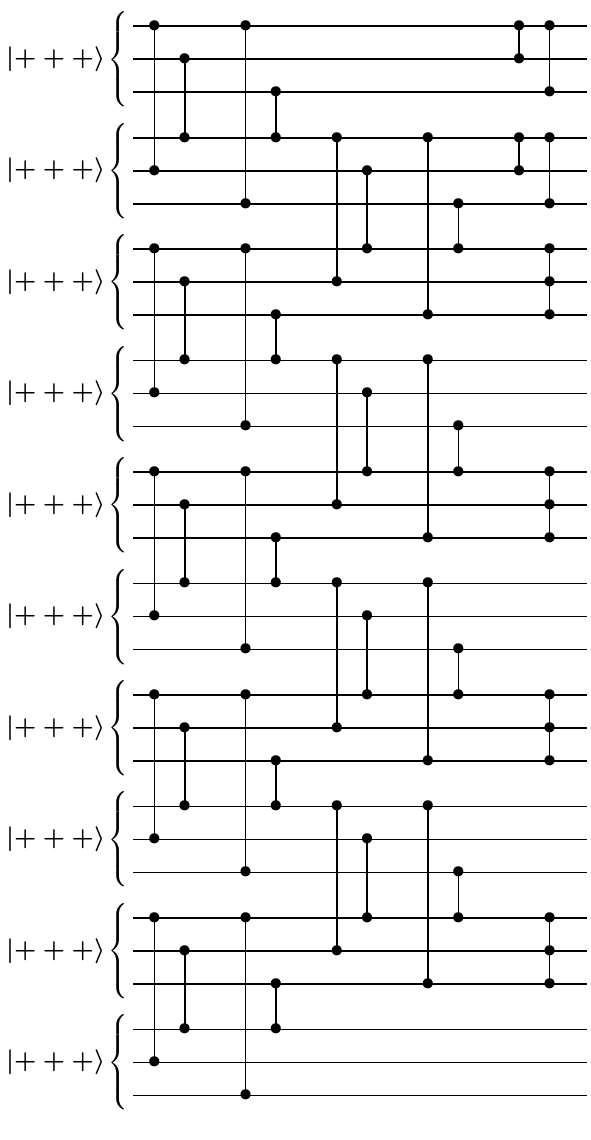}
\caption{Logical \ac{dcz} circuit. Each $\ket{+\!+\!+}$ input state indicates a single $\code$ code block, encoded using the circuit in \cref{fig:prep-circuit}. All qubits are measured in the $X$ basis at the end of the circuit.}
\label{fig:double-cz-circuit}
\end{figure}

The logical circuit, shown in \cref{fig:double-cz-circuit}, begins with simultaneous preparation of ten code blocks in $\lvert +++\rangle_L$. The circuit applies two double-CZ primitives to each of the nine neighboring block pairs, efficiently spreading entanglement between blocks; this requires 36 physical CZs on top of the 100 CZs required for state preparation. Four logical intrablock $\overline{\text{CCZ}}$ gates introduce non-Clifford structure and are implemented by physical $T$ gates. The circuit concludes with physical $X$-basis measurements and reconstruction of the logical measurement outcomes.

The ideal pre-measurement state is a hypergraph state with entanglement spanning all 30 logical qubits. The single-basis measurements used here cannot independently certify this entanglement or determine the quantum-state fidelity. Instead, we assess how closely the measured samples reproduce features of the ideal output distribution.

\subsection{Sampling metric and ideal support}

Ideal measurement of the \ac{dcz} state produces a distribution $p(x)$ that is uniform on a support $S$ of size $|S|=2^{18}$, such that $p_S\equiv p(x|x\in S)=|S|^{-1}$. The full 30 qubit state-space encompasses $D=2^{30}$ bitstrings upon projection, so a bitstring drawn uniformly from this space lies in $S$ with probability $|S|/D=1/4096$.

We quantify agreement with the ideal distribution using the \ac{nlxeb} fidelity score \cite{bluvstein2024logical, arute2019quantum},

\begin{equation}\label{eq:xeb}
F_{\mathrm{XEB}}=\frac{\,\frac{1}{N}\sum_{s=1}^N p(x_s)-1/D}{\sum_x p(x)^2-1/D}
\end{equation}

\noindent where $\{x_s\}$ are the $N$ samples accepted under the specified postselection policy. The formula uses uniformly random sampling as a zero-score baseline and is normalized to unity for ideal sampling. Positive scores indicate that observed samples preferentially occupy outcomes favored by the ideal distribution, relative to this uniform baseline.

A limitation of the \ac{nlxeb} metric is that, for fixed probability of observing supported samples, meaningful variations in the support-conditioned distribution, i.e. $\hat{p}_{\text{obs}}(x|x\in S)$, do not impact the score. For example, supported samples could be distributed uniformly across $S$ or concentrated on a small subset without changing the \ac{nlxeb} score. We therefore use the score to quantify support-based agreement and complement it with an examination of the measured marginal distributions in \cref{subsec:dcz_errs}.

\subsection{Full-register sampling results}

From $88{,}218$ raw shots, strict postselection retains 39 complete 30-bit logical strings, of which eight lie in the ideal support. Applying single-erasure recovery to the same raw dataset retains $1{,}408$ strings, including 96 supported samples. Within each accepted dataset, no supported bitstring is observed more than once.

The corresponding \ac{nlxeb} estimates and confidence intervals (CIs) are $20.5\%\,[5.8,44.2]$ under strict postselection and $6.8\%\,[4.6,9.6]$ with single-erasure recovery. These are maximum-likelihood estimates of the population \ac{nlxeb} scores for the respective accepted distributions. CIs use anytime-valid inference at the 95\% level (Appendix \ref{app:stats})\footnote{c.f. $[9.27\%,\,36.45\%]$ Clopper-Pearson CI \cite{nist_binomial_confidence_intervals}}. \Cref{tab:samples} summarizes the counts and statistical estimates.

Single-erasure recovery increases the number of supported samples obtained from the same raw dataset by a factor of twelve, while reducing the estimated \ac{nlxeb} score within the accepted distribution. This comparison illustrates the tradeoff between sample yield and conditional output quality discussed in \cref{sec:ps_policy}. Indeed, one can extend to intermediate policies which vary the maximum number of blocks requiring single-erasure recovery for acceptance between zero and ten, further filling out this tradeoff, as shown in \cref{fig:dcz_deeper_dive}a. 

\subsection{Distribution Structure and Error Mechanisms}\label{subsec:dcz_errs}

\begin{figure*}[t!]
\includegraphics[width=\textwidth]{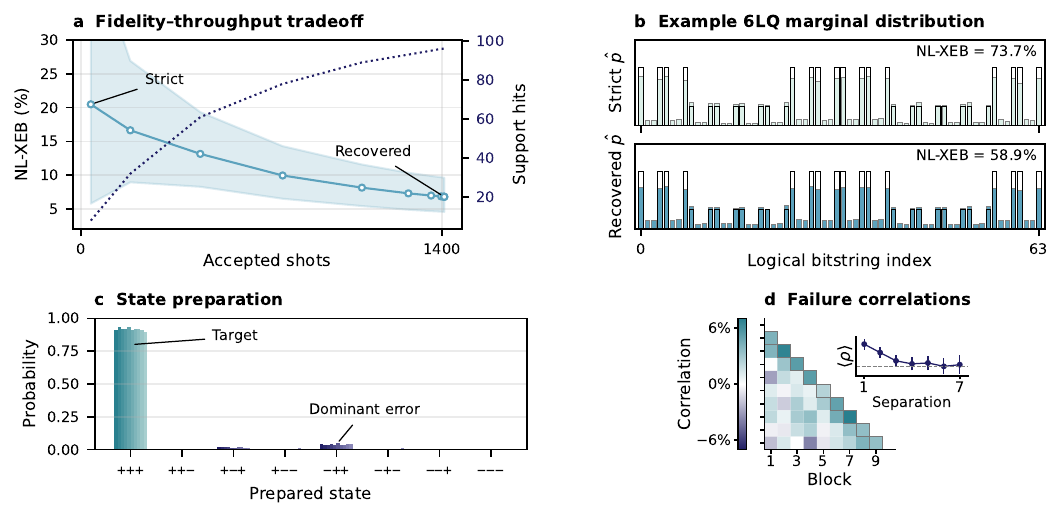}
\caption{\textbf{Logical-state preparation and \ac{dcz} circuit performance} (a) Full-register \ac{nlxeb} score versus accepted shots, parameterized by the permitted number of single-erasure recoveries. Strict postselection corresponds to 0 recoveries, the recovered policy from the main text allows for recovery on all ten blocks, and the nine other intermediate policies are also plotted. Shading indicates 95\% confidence intervals. The dotted curve gives the number of accepted outcomes in the ideal distribution’s support (right axis). (b) Example six-logical-qubit marginal distribution for blocks 3 and 4 under strict postselection and single-erasure recovery. Filled bars show measured probabilities and black outlines show ideal probabilities. (c) Logical $X$-basis outcome distributions following state preparation and strict postselection. Within each outcome, bars represent blocks 1–10 from left to right. Teal highlights the target +++ outcome; purple shows other outcomes, including the dominant -++ error. (d) Pairwise Pearson correlations between block stabilizer-failure indicators, conditioned on survival of all 80 atoms and without stabilizer postselection or recovery. Outlines identify neighboring blocks along the coupling chain. The inset shows the mean correlation $\langle\rho\rangle$ versus block separation, with pointwise 95\% confidence intervals from whole-shot bootstrap resampling. The enhanced nearest-neighbor correlations indicate an association with interblock connectivity, without uniquely identifying the underlying error mechanism.}
\label{fig:dcz_deeper_dive}
\end{figure*}

\begin{table*}
\centering\small
\begin{tabular}{c|c|c|c|c|c}
Analysis Policy & Accepted & Supported Samples  &  Success Rate & Sampling Score & Confidence\\
 & $N$ & $K$  &  $K/N_{\rm raw}$ & $F_{\mathrm{XEB}}$ & $95\%$ Int. \\
\hline
Strict Postselection & 39 & 8  & $0.091\times10^{-3}$ & $20.5\,\%$  & [5.79\,\%,\,44.19\%] \\
Single-Erasure Recovery & 1408 & 96 & $1.088\times10^{-3}$  & $6.8\,\%$ & [4.55\,\%,\,9.61\%] \\
\end{tabular}
\caption{Thirty-logical-qubit \ac{dcz} results from $N_{\rm raw}=88{,}218$ raw shots. Two analysis policies are applied to the same set of data: the first with strict postselection, and the second with recovery of a single erasure per block. A supported sample is a decoded string that has nonzero probability in the ideal measurement distribution, which is uniform across $2^{18}$ of $2^{30}$ allowed bitstrings.}
\label{tab:samples}
\end{table*}

To examine output structure beyond support membership, we study six-logical-qubit marginals of the \ac{dcz} output, applying postselection only to the selected block pair. Relaxing postselection on the remaining blocks increases the accepted sample count, allowing individual outcome probabilities to be resolved in the smaller outcome space. These distributions characterize locally accepted samples rather than the globally accepted ensemble used for the full-register score. The ideal marginals are nonuniform, so comparing observed and ideal probabilities qualitatively reveals structure beyond support membership. We partition the ten-block register into five disjoint pairs, \((1,2),(3,4),\ldots,(9,10)\), noting that the full circuit includes interactions both within and between these pairs. \Cref{fig:dcz_deeper_dive}b shows the marginal distribution estimates for a representative block pair. Under strict postselection, observed sample frequencies align closely with the ideal marginal distribution, shown as black unfilled frames. The main features of the ideal distribution remain visible after single-erasure recovery, although the pair-averaged \ac{nlxeb} decreases from $69.3(5)\%$ to $53.7(4)\%$, accompanied by increased population on unsupported outcomes \footnote{Throughout this subsection, parenthetical uncertainties denote symmetrized 95\% confidence intervals, using the larger displacement of either bound from the estimate. Intervals for block- and pair-averaged quantities use whole-shot bootstrap resampling; atom-retention intervals use the Clopper--Pearson construction.}.

To establish a baseline for interpreting the full-circuit results, we analyze a state-preparation-only control that omits the reconfiguration and logical gates between initialization and $X$-basis readout. In this control, we observe the target $|+++\rangle_L$ outcome $91.8(9)\%$ of the time under strict postselection, averaged over the ten blocks. The dominant erroneous triplet, $|-++\rangle_L$, is observed in $4.0(5)\%$ of trials, consistent with the noted low-weight failure mode of the encoding circuit. The other six erroneous outcomes split the remaining $4.2\%$. We should not directly compare \ac{nlxeb} scores for state preparation and \ac{dcz}, since the differing output distributions have different error sensitivities. We can, however, project a reference score where the observed noisy state preparation is followed by a noiseless circuit body. In particular, we model the accepted control outcomes as a mixture of logical $\overline{Z}$ errors on $\lvert+++\rangle_L$, distributed independently across blocks according to their measured outcome probabilities. Conveniently, logical $\overline{X}$ errors leave the prepared $\lvert+++\rangle_L$ state unchanged, while logical $\overline{Z}$ errors commute through the diagonal circuit and become bit flips in the output sample \footnote{Physical $Z$ errors rejected by the control's stabilizer check remain detectable after the ideal diagonal circuit. However, physical $X$ errors invisible to the control's $X$-basis readout can propagate into additional errors during the circuit body. These effects are not included in the effective logical-error model.}. Averaging over these error patterns over the ideal supported strings gives $P_{\mathrm{ref}}\approx F_{\mathrm{XEB}}\simeq52.3\%$, providing a circuit-specific reference against which to compare the observed \ac{dcz} scores. Since some logical error patterns map supported strings back into the support, a naive product of target-triplet probabilities ($\simeq42.6\%$) overestimates the limitations imposed by state-preparation.

The state-preparation control experiment also characterizes atom loss free from the confounding influence of the \ac{mcr} sequence. The Rydberg states used to mediate CZ interactions are anti-trapped by the tweezers, so we \textit{drop} the traps, i.e. extinguish the trapping light, during CZ gate operation. These trap drops are global even though CZ gates are performed individually. Two possible contributions to CZ-associated loss are atoms escaping during the trap drop and residual Rydberg population left by incomplete de-excitation when the traps are restored. In the state-preparation control, all 80 atoms survived with probability $23.5(7)\%$. For comparison, a separate characterization of the three-movement sequence in isolation gave full-register survival of $37.4(23)\%$. These controls indicate that loss from CZ gates and motion impose comparable sampling overheads for the sequences studied here. Both CZ-associated loss mechanisms may worsen for hotter atoms, through increased escape during trap drops and broader distribution of Rydberg Rabi frequency due to thermal motion. Therefore, loss is expected to accelerate across a circuit. Guided by this reasoning, we optimized our movement parameters to minimize post-move temperature rather than maximize movement-only retention. Alternate runs optimized for retention during motion yielded lower full-circuit retention.

Stabilizer violations impose an additional acceptance penalty beyond atom loss. For example, the probability of a single block passing the parity check given that all its atoms were retained decreases from $78.8(4)\%$ after state preparation to $57.8(1)\%$ after the full \ac{dcz} circuit. This approaches the $50\%$ pass probability of uniformly random physical measurement strings, but does not imply that the accepted samples have lost most of their logical information. For illustration, consider a model where the eight physical measurement outcomes flip with IID probability $p_X$, giving an even-parity probability $[1+(1-2p_X)^8]/2$. In this model, a pass probability of $57.8\%$ corresponds to $p_X\simeq10.3\%$, meaning approximately $72\%$ of accepted measurements would be error-free. Substantial output structure can persist despite a high rate of stabilizer violations, which is consistent with the marginal distributions discussed above.

Expanding to full-register analysis, the fraction of records passing all ten stabilizer checks conditioned on all 80 atoms surviving decreases from $11.1(18)\%$ to $1.2(4)\%$ between the state-preparation control and the full circuit results. We can test whether results are consistent with independent block failures by comparing the ten-check pass probability with the product of individual block pass probabilities, evaluating both within the subset of records in which all 80 atoms survive. For state preparation, the observed joint acceptance of $11.15\%$ is consistent within uncertainty with the independent prediction of $10.33\%$. For the full \ac{dcz} circuit, the observed joint acceptance of $1.17\%$ is significantly higher than the independent prediction of $0.65\%$, with the difference resolved at the 95\% confidence level. The pairwise analysis in \cref{fig:dcz_deeper_dive}d further resolves this dependence, showing enhanced stabilizer-failure correlations between neighboring blocks along the coupling chain. This spatial pattern is consistent with error propagation through interblock gates, although it does not uniquely identify the underlying mechanism.

\section{Mortgage pooling with a classically trained IQP circuit}
\label{sec:application}

\begin{figure}[htb]
\centering
\includegraphics[width=.4\textwidth]
{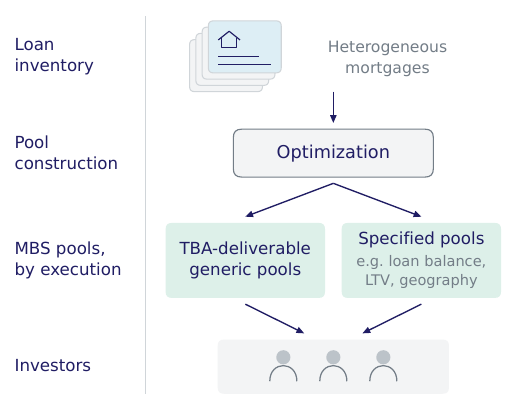}
\caption{Illustration of mortgage pooling. Loans are grouped into mortgage-backed security (MBS) pools. Generic collateral is delivered into the TBA market, while loans with desirable characteristics are placed in specified pools that trade at a premium; both trade in the secondary MBS market. The optimization model considered here addresses the pool-construction stage.}
\label{fig:pooling_schematic}
\end{figure}

Residential mortgages are long-lived (often decades-long), heterogeneous assets that are cumbersome to trade individually. Securitization addresses this problem by combining eligible loans into mortgage-backed securities whose cash flows can be sold to capital-market investors. Pooling therefore allows mortgage originators to convert loan inventories into tradable securities, recycle funding into new lending, and access the liquidity of the secondary MBS market \cite{Fuster2025, Vickery2013}. The composition of a pool nevertheless matters because differences in loan balance, geography, and prepayment behavior affect security value. In the agency market, issuers can place generic collateral into the liquid to-be-announced (TBA) market while reserving loans with desirable characteristics for specified pools that command a premium \cite{Gao2015, Huh2020}. The pooling problem is consequently a constrained assignment problem in which an issuer (e.g., a bank) seeks a valuable partition of its mortgage inventory while satisfying eligibility and pool-composition requirements. \cref{fig:pooling_schematic} illustrates the complete process. The optimization problem that we study represents the pool-construction stage of this pipeline.

Let $\mathcal{M}=\{1,\dots,m\}$ denote the mortgages and $\mathcal{P}=\{1,\dots,p\}$ the candidate pools. Mortgage $i$ has balance $b_i$, and assigning it to pool $j$ yields value $\pi_{ij}$. We introduce binary assignment variables $x_{ij}$ and pool-activation variables $y_j$. The total balance assigned to pool $j$ is
\begin{equation}
W_j=\sum_{i\in\mathcal{M}} b_i x_{ij}.
\end{equation}
The classical pooling problem can then be written as the binary \ac{lp}
\begin{equation}
\begin{aligned}
\max_{x,y}\quad
    & \sum_{i\in\mathcal{M}}\sum_{j\in\mathcal{P}} \pi_{ij}x_{ij} \\
\mathrm{s.t.}\quad
    & \sum_{j\in\mathcal{P}} x_{ij}\le 1,
      \qquad i\in\mathcal{M},\\
    & F_j y_j \le W_j \le C_j y_j,
      \qquad j\in\mathcal{P},\\
    & -\Delta-M(2-y_j-y_k)\le W_j-W_k \\
    & \hspace{1.55cm}\le \Delta+M(2-y_j-y_k),
      \qquad j<k,\\
    & x_{ij},y_j\in\{0,1\}.
\end{aligned}
\label{eq:pooling_milp}
\end{equation}
Here $F_j$ and $C_j$ specify the minimum and maximum balance of an active pool. The cross-pool constraint limits balance differences between active pools, while the Big-$M$ term removes this restriction whenever either pool is inactive. Practical mortgage pooling models typically include many additional details, such as eligibility filters, concentration limits, and other operational rules, which we omit here in order to keep the formulation compact and to make the subsequent reformulation transparent \cite{Fuster2025,Huh2020}.

Our approach to applying a quantum computer to mortgage pooling is based on the co-design of the application and algorithm formulation with the quantum code and hardware implementation. While the \ac{qaoa} provides a natural approach to solving the mortgage-pooling QUBO~\cite{farhi2014quantum}, the desire to scale to larger problem instances requires accounting for the cost of encoded execution.
Namely, QAOA’s continuously parameterized rotation gates offer a high degree of ansatz expressivity, but generally incur non-Clifford synthesis overhead in standard discrete fault-tolerant gate sets, with costs that increase with the required precision~\cite{ross2016optimal}.
These considerations motivate a discrete IQP ansatz tailored to the logical operations supported efficiently by the chosen encoding and the available experimental resources, creating a tradeoff between resource efficiency and ansatz expressivity.

\subsection{QUBO Formulation}

The \ac{lp} in \cref{eq:pooling_milp} is the natural classical representation, but it is not directly in a form suitable for optimization on a quantum computer. We can make the problem easier to implement by reformulating it as a QUBO (quadratic unconstrained binary optimization) problem in which the mortgage assignments can be mapped to quantum hardware \cite{Lucas_2014}. In this setting, auxiliary binary variables are costly because each additional bit increases the logical problem size and can increase the resources required for hardware embedding. We consequently avoid binary slack variables and encode the inequality constraints with quadratic interval penalties.

The objective is converted from maximization to minimization through
\begin{equation}
H_{\mathrm{obj}}
=-\frac{1}{S_{\mathrm{obj}}}
\sum_{i\in\mathcal{M}}\sum_{j\in\mathcal{P}}\pi_{ij}x_{ij},
\end{equation}
where $S_{\mathrm{obj}}$ fixes the objective scale. Because the classical model permits a mortgage to remain unassigned, the assignment constraint only needs to forbid multiple assignments. This is imposed exactly by
\begin{equation}
H_{\mathrm{assign}}
=\sum_{i\in\mathcal{M}}\sum_{j<k}x_{ij}x_{ik}.
\end{equation}
The term vanishes when mortgage $i$ appears in at most one pool and becomes positive as soon as two assignments are selected. The minimum-fill and capacity bounds define an interval for each active pool. Without introducing slack bits, we encode this interval using
\begin{equation}
H_{\mathrm{pool}}
=\frac{1}{S_{\mathrm{pool}}}
\sum_{j\in\mathcal{P}}
\left(W_j-C_jy_j\right)
\left(W_j-F_jy_j\right).
\end{equation}
For an active pool this expression is non-positive between the minimum fill and capacity and positive outside the allowed interval. When a pool is inactive, it reduces to a positive penalty for assigning a nonzero balance to that pool. Since this construction assigns different negative energies to different feasible balances, it should be viewed as a soft quadratic interval penalty rather than an exact zero-energy representation of the inequality. The cross-pool restriction is treated in the same way. Defining the activation-dependent tolerance
\begin{equation}
\Delta_{jk}^{\mathrm{eff}}
=\Delta+M(2-y_j-y_k),
\end{equation}
we use
\begin{equation}
H_{\mathrm{cross}}
=\frac{1}{S_{\mathrm{cross}}}
\sum_{j<k}
\left[
(W_j-W_k)^2-
\left(\Delta_{jk}^{\mathrm{eff}}\right)^2
\right].
\end{equation}
When both pools are active, this term is nonpositive whenever their balance difference lies within the prescribed tolerance and positive outside it. If either pool is inactive, the enlarged tolerance relaxes the coupling. As with the pool-balance term, the slack-free construction trades an exact feasibility encoding for a smaller binary representation.

The complete QUBO Hamiltonian is therefore
\begin{equation}
H_{\text{QUBO}}
=H_{\mathrm{obj}}
+\lambda_{\mathrm{a}}H_{\mathrm{assign}}
+\lambda_{\mathrm{p}}H_{\mathrm{pool}}
+\lambda_{\mathrm{c}}H_{\mathrm{cross}},
\label{eq:complete-qubo}
\end{equation}
where the penalty coefficients $\lambda_{\mathrm{a}}, \lambda_{\mathrm{p}}$ and $\lambda_{\mathrm{c}}$ control the impact of violating the feasibility constraints on $H_{\text{QUBO}}$. This decomposition preserves a direct correspondence between the original pooling requirements and the terms of the binary energy function while avoiding the additional logical qubits required for explicit slack variables.

\subsection{Train on CPU/GPU, sample on QPU}
\label{subsec:mp-training}
The ability to train IQP circuits with respect to some Hamiltonian (expressed as a sum of tensor products of Pauli-$Z$ strings) requires evaluating the expectation value of that Hamiltonian for various fixed parameter instances of the IQP state. We use a classical optimizer to search over candidate IQP circuits to find an ansatz that samples low-energy solutions to the QUBO in \cref{eq:complete-qubo} and is code-compatible for a more efficient hardware implementation.

While such expectation values can be computed from repeated preparation and evaluation of the parameterized IQP circuit, it is also possible to efficiently compute the expectation values of interest classically \cite{recio2025iqpopt}. In particular, the classical optimizer can efficiently evaluate the cost function $E(\bm\theta) = \bra{\psi_{\bm\theta}} H_{\text{QUBO}} \ket{\psi_{\bm\theta}}$ in polynomial time by exploiting the IQP circuit structure and the fact that \cref{eq:complete-qubo} only contains terms up to second order (see Appendix \ref{app:iqp-expectation} for more details). Further, the associated computation is amenable to GPU-acceleration.
Specifically, for an IQP circuit preparing $\ket{\psi_{\bm\theta}}=H^{\otimes n}D_{\bm\theta} H^{\otimes n}\ket{0}^{\otimes n}$, where $D_{\bm\theta}\ket{z} = e^{i \phi_{\bm\theta} (z)}\ket{z}$, the expectation value $\langle Z_s \rangle_{\bm\theta}$ of a Pauli string $Z_s$ supported on the qubit set $s=\{i,j,\dots,k\}$ with weight $|s|$, can be computed analytically using an expression that contains $\mathcal{O}(2^{|s|})$ terms~\cite{leontica2024exploring}.
 Although it is computationally efficient to classically evaluate the cost function, sampling individual bitstrings from the probability distribution defined by $\ket{\psi_{\bm\theta}}$ can still be classically inefficient~\cite{kurkin2025universality, recio2025train}.

We carefully construct the unitary $D_{\bm\theta}$ from logical gates supported by the $\code$ code. As mentioned, instead of searching over continuous rotation gates, like $R_Z(\theta)$, we restrict the ansatz search to discrete $Z, CZ, CCZ$ gates within code patches and transversal $CX$ gates between adjacent code patches. Therefore, the trainable parameter vector $\bm\theta \in \{0,1\}^G$ is instead composed of binary values that indicate the presence or absence of each discrete gate out of the total $G$ possible gates allowed in the ansatz. We use the \texttt{nevergrad} optimizer to search this discrete space~\cite{nevergrad}.
Additionally, the discrete gates considered are involutory since $Z^{2\theta_i} = CZ^{2\theta_i} = CCZ^{2\theta_i} = CX^{2\theta_i} = I$ (for $\theta_i \in \mathbb{Z}$), meaning that widening the parameter vector to include non-binary integer values achieves the same effect as optimizing for the presence or absence of a gate (with absence corresponding to the identity, $I$) in the circuit. 

Drawing inspiration from the hardware-compatible structure of the interblock entangling circuit (see \cref{fig:double-cz-circuit}) studied in \cref{sec:experiment}, the particular construction of the $D_{\bm\theta}$ discrete ansatz involved the following sequence of gates: 
\newline
\begin{enumerate}
    \item A parameterized layer of \(\displaystyle \bigotimes_i \overline{Z_i}\) on all logical qubits.

    \item\label{layer:CZ} A parameterized layer of \(\displaystyle \bigotimes_{\langle i,j\rangle_{\mathrm{intra}}} \overline{CZ}_{ij}\) on all code blocks.

    \item\label{layer:CCZ} A parameterized layer of \(\displaystyle \bigotimes_{\langle i,j,k\rangle_{\mathrm{patch}}} \overline{CCZ}_{ijk}\) on the intra-patch three logical qubits.

    \item A non-parameterized transversal \(\displaystyle \bigotimes_{\langle i,j\rangle_{\mathrm{inter}}} \overline{CX}_{i\rightarrow j}\) ladder across code blocks.

    \item A parameterized repetition of the layer from \ref{layer:CZ}.

    \item A non-parameterized repetition of the layer from \ref{layer:CCZ}.

    \item A parameterized targeted \(\displaystyle \bigotimes_{(l,m) \in S} \overline{CX}_{l\rightarrow m}\) between select logical qubits (in $S$) randomly selected and hardcoded for the ansatz beforehand.
\end{enumerate}

In principle, a completely parameterized ansatz should contain the ability to sample the lowest-energy bitstring by simply dropping all other gates aside from the relevant $Z$ gates on qubits whose state needs to be flipped. However, such an outcome--particularly, finding the exact ground state during the optimization process--is unlikely due to the underlying difficulty of the mortgage pooling problem for a classical optimizer. On the other hand, to avoid biasing the optimizer towards potentially trivial single-bitstring states, the ansatz treats the transversal $CX$ ladder as non-parameterized and thus enforces its presence for all IQP circuits under consideration. Furthermore, to encourage creation of cubic monomial interaction in the IQP phase polynomial, one layer of $CCZ$ gates is hardcoded to be non-parameterized in the ansatz as well.

Even with such a requirement, to ensure exploration of a broad range of $\code$-friendly circuit structures most capable of yielding low expectation values, $E(\bm\theta)$, for the mortgage pooling problem, variant ansatzes were also considered; specifically, those that allowed for differing directionality of the tuple of transversal $CX$ between sequential code blocks. In addition, targeted $CX$s were included in the ansatz to facilitate selective cross-code block-qubit interactions beyond the structured interactions enabled by the transversal $CX$ layer. Due to the overhead of logically performing a targeted $CX$ in the $\code$, these gate operations were relegated to the last layer of the ansatz, so that they could be implemented via classical post-processing without introducing any byproduct gates from commutation.

\begin{figure}[tbh]
\centering
\includegraphics[width=.47\textwidth]{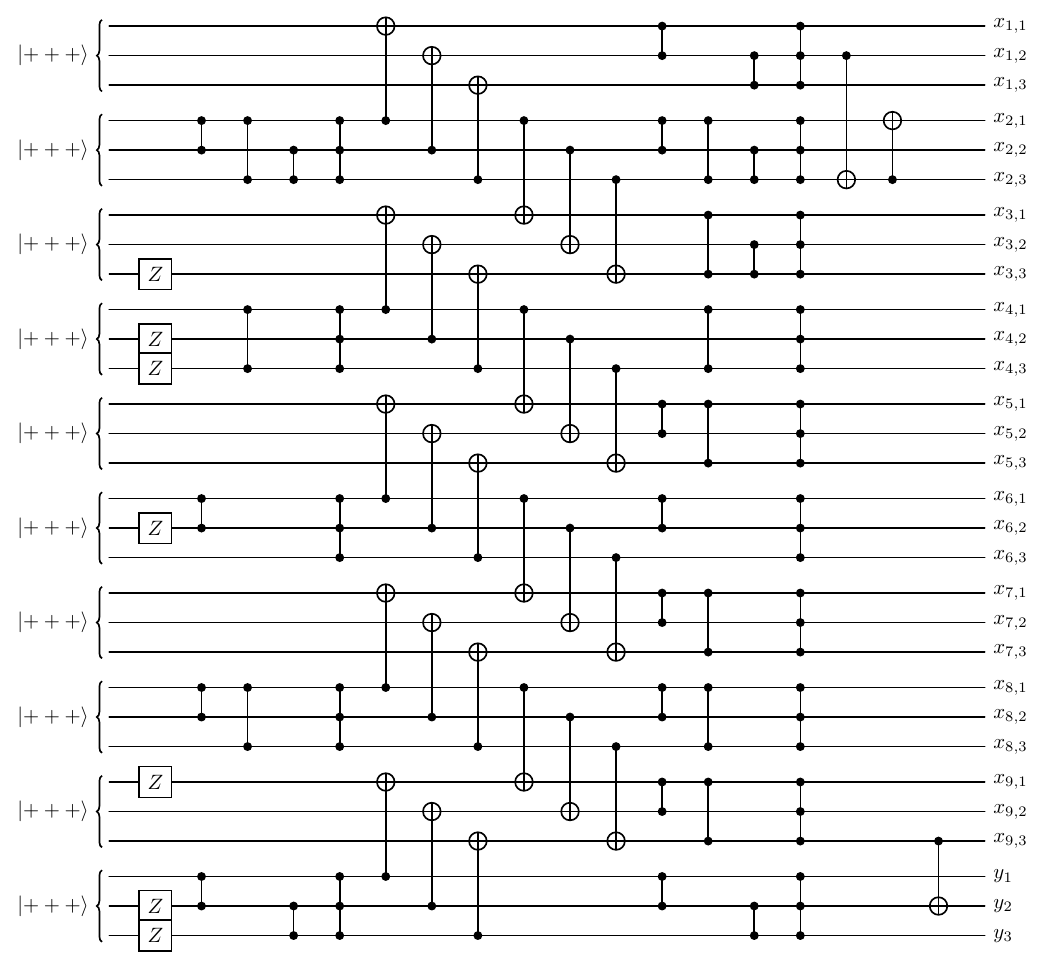}
\caption{Optimized IQP circuit for a selected instance of the mortgage-pooling QUBO. The mapping of the Boolean variables of the spin Hamiltonian to the logical qubits is shown via variables at the end of the wires. Similar to \cref{fig:double-cz-circuit}, each $\ket{+\!+\!+}$ input state indicates a single $\code$ code patch with all qubits measured terminally in the $X$ basis.}
\label{fig:mp-circuit}
\end{figure}

\begin{figure}[h]
\centering
\includegraphics[width=\linewidth]{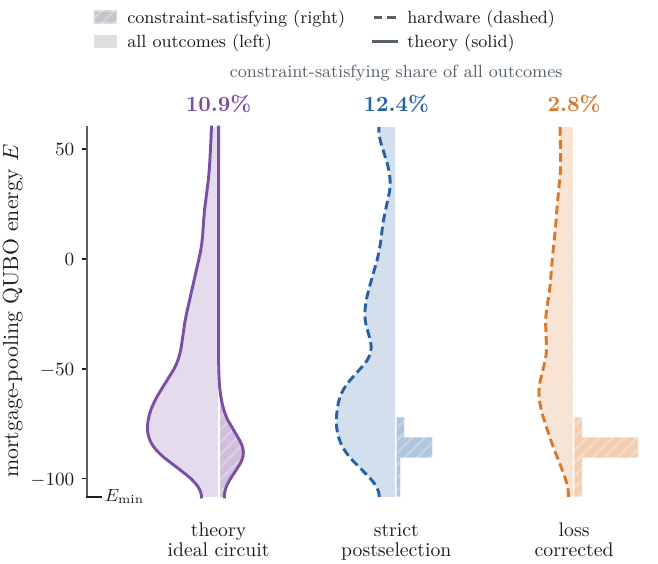}
  \caption{%
    \textbf{Energy distributions of the mortgage-pooling QUBO for the ideal
    circuit and for hardware data.}
    Each column shows the distribution of QUBO energy $E$ over all measured
    outcomes (left of the spine) and over the constraint-satisfying outcomes
    only (right of the spine). Columns are the ideal trained circuit (theory,
    solid outline) and hardware data with strict postselection and with loss
    correction (dashed outlines). The percentage above each column is the
    share of all outcomes that satisfy the constraints.
    Left-hand outlines and the theory right-hand outline are Gaussian kernel
    density estimates (bandwidth 9 energy units, reflected at the global
    minimum $E_{\min}$), scaled so that lobe areas reflect each distribution's
    total outcome mass. For hardware, the right-hand side is instead a
    histogram of the feasible shots (9-unit bins), with bar length showing
    shots per bin on a common scale for both columns. Strict postselection has
    13 feasible shots out of 105, and loss correction has 22 out of 786. 
  }\label{fig:pooling_viz}
\label{fig:ideal_mp_histogram}
\end{figure}

Following such considerations for a suitable ansatz amenable to sampling low-energy solutions to the mortgage pooling problem, and using a budget of at most 5000 optimizer iterations for the \texttt{nevergrad} optimizer, we obtained an optimized circuit for a select 30-variable mortgage pooling problem instance (see Appendix \ref{app:qubo}) after repeat trials with different variant ansatzes. The resulting best circuit obtained is shown in \cref{fig:mp-circuit}. Sampling such a circuit on a quantum computer would then preferentially produce low-energy solutions to the original pooling problem. A simulated probability histogram from ideally sampling the optimized IQP circuit from \cref{fig:mp-circuit} is shown in \cref{fig:ideal_mp_histogram}, illustrating the breakdown of constraint-breaking and constraint-preserving solutions in the optimized IQP superposition state. 

In executing the IQP circuit in \cref{fig:mp-circuit}, we leveraged various hardware-aware compilation techniques, preserving the evolution induced by the ideal logical circuit while reducing the physical circuit complexity. In particular, we used the fact that a CNOT gate leaves a bare $\ket{+\!+\!+}$ unchanged to reduce the number of transversal CNOTs required after state preparation to zero (after also commuting any $Z$ gates needed to do so). We also performed the trailing, terminal, targeted CNOTs classically by applying the linear map induced by the CNOTs from pushing them past the terminal Hadamards before measurement. Specifically, for raw decoded logical bits, $b_i$, corresponding to the $i$-th logical qubit, the post-processing applied is given by,
\begin{align}
b'_1&=b_1\oplus b_5, \\
b'_5&=b_5\oplus b_3,\\
b'_{26}&=b_{26}\oplus b_{28},
\end{align}
with all other bits unchanged.

\subsection{Experimental results}
We executed the trained mortgage-pooling circuit shown in \cref{fig:mp-circuit}, and results are summarized in \cref{fig:pooling_viz}. After applying the optimizations discussed at the end of \cref{subsec:mp-training}, we executed a physical circuit containing 5 GR gates, 95 single-qubit gates, 100 two-qubit gates, no \ac{mcr}, and a final terminal measurement; no physical two-qubit gates are required after state preparation, making for a relatively easier circuit than \ac{dcz}.

The ideal output distribution of this circuit has support on exactly \(2^{15}\) of the \(2^{30}\) possible logical strings, and of those, only 90 supported strings satisfy the original pooling constraints. Critical to success, those 90 constraint-satisfying solutions carry approximately 10\% of the probability mass in a faithfully reproduced wavefunction, reflecting the concentration of probability on feasible assignments achieved through training.

Out of 9,105 raw shots, strict postselection retained $1.15\%$, of which $58\%$ lay in the support of the ideal output distribution. The corresponding \ac{nlxeb} score was $64.3\%$ [$29.7$, $104.2$]. Thirteen samples satisfied the original pooling constraints. The solution displayed
in~\cref{tab:payoff} assigns eight of the nine mortgages and has a payoff
of $98.73$, or $89.7\%$ of the exact optimum $110.02$ on the \ac{lp}
instance. Its energy in the QUBO formulation from \cref{eq:complete-qubo}
is $-106.85$. Reanalyzing the dataset with recovery of up to one erasure
per patch increased the number of constraint-satisfying samples from $13$ to $22$, an increase of approximately $69\%$, without improving the best observed \ac{qubo} energy. Similar to the twelvefold increase in supported samples observed for \ac{dcz} under erasure-recovery, this result motivates recovery as a means of obtaining additional useful samples from a fixed experimental dataset. Since recovery retains all strictly accepted samples, these additional candidates cannot worsen the best solution available.

\begin{table}
\centering
\begin{tabular}{lcr}
\hline
Pool & Mortgages & Balance \\
\hline
1 & $5,7,8$ & 353 \\
2 & $4,6,9$ & 361 \\
3 & $2,3$ & 324 \\
Unassigned & $1$ & 215 \\
\hline

\multicolumn{2}{l}{Solution payoff} & 98.73 \\
\multicolumn{2}{l}{Optimal payoff} & 110.02 \\
\multicolumn{2}{l}{Solution payoff / optimum} & $89.7\%$ \\
\hline
\end{tabular}
\caption{The best experimentally sampled feasible mortgage pool assignment for the linear program instance,
with mortgage assignment obtained from the binary assignment variables numbered as in Appendix~\ref{app:qubo}.}\label{tab:payoff}
\end{table}

\section{Discussion}
\label{sec:discussion}

We have presented two experiments combining code-specific logical operations to implement sampling tasks on thirty logical qubits encoded in ten $\code$ blocks. In the first, we sampled outputs from a connected, degree-3 hypergraph circuit whose target is a thirty-logical-qubit entangled state and obtained 20.5~\% \ac{nlxeb} fidelity. In the second, we sampled solutions to a mortgage pooling problem encoded in a \ac{qubo} and identified a solution that achieves~89.7 \% of the available payoff. In the latter demonstration, faithful quantum execution served to preserve a bias toward useful bitstring solutions established during the offline classical training phase. Together, these experiments demonstrate how algorithm, encoding, compilation, and hardware choices can expand the capabilities of a quantum processor.

Compiling circuits to limit the number of atom transports minimized accumulated error due to movement-induced dephasing and heating, and thereby helped control the shot overhead due to postselection. In-place entangling gates on Sqale allow the qubits to remain in a fixed storage array arrangement as long as the available fourfold nearest-neighbor connectivity supports the required circuit operations. Thus, grouping gates with compatible connectivity allows multiple entangling moments to execute within a single arrangement. The \ac{dcz} experiment required one reconfiguration comprising three movements, while recompilation of the mortgage-pooling circuit eliminated the requirement for reconfiguration entirely. In neutral-atom systems transport is anticipated to remain the longest-duration mid-circuit operation. Associated decoherence and motional excitation can cause loss and degrade subsequent gates, and relatively slow \ac{mcr} operations also threaten practical end-to-end application runtimes. Therefore, while \ac{mcr} is a key architectural advantage of neutral atom platforms, further development of compilation techniques that minimize movement, while including it where most impactful, is an important priority alongside direct improvement in movement fidelity and speed. 

In the mortgage-pooling application demonstration, classical offline training provided a complementary reduction in shot overhead by eliminating the need for quantum sampling during circuit optimization. 
We deliberately chose an \ac{iqp} circuit family for which the expectation values defining the training objective could be computed efficiently classically, enabling thousands of offline optimizer iterations without quantum hardware evaluations. 
The optimized output distribution was then sampled on the quantum hardware. This hybrid division of labor assigns tractable objective evaluation to classical computation. For the specific circuit used here, efficient classical output sampling is also possible; the "train classical, deploy quantum" paradigm extends to more general cubic-phase \ac{iqp} circuits, including instances for which no efficient classical sampling method is known~\cite{bremner2016average}.

Postselection yield is a challenge in near-term quantum circuit demonstrations relying on quantum error detection and postselection instead of quantum error correction, and these experiments are not an exception: Despite reductions in the overall sampling burden described above, low postselection yield remained a bottleneck. 
Strict postselection retained only 0.04\% of raw shots in the \ac{dcz} experiment and 1.15\% in the mortgage-pooling experiment. 
For fixed, block-wise acceptance policies, larger registers and deeper circuits will further increase the number of raw shots needed. While transition to multi-round quantum error correction is the full solution to these challenges, improvements in gate fidelities and movement performance can enable practical yields from deeper and broader circuits. These physical improvements complement strategies that recover useful information from shots that strict postselection would otherwise discard.

In the \ac{dcz} and mortgage-pooling demonstrations, recovery of a single erasure per patch was implemented via classical post-processing to enable twelvefold and 69~\% increase in supported and constraint-satisfying solutions, respectively, at the cost of reduced \ac{nlxeb}. Recovery from a wider set of errors, including Pauli errors and higher-weight losses, is possible for larger code distance. As discussed in detail in Appendix \ref{app:tesseract}, the $|+++\rangle^{\otimes 10}$ preparation results presented in \cref{subsec:dcz_errs} can be reinterpreted as preparation of $|+0+0+0\rangle_L^{\otimes 5}$ in five $[[16,6,4]]$ blocks. In this dataset, strict postselection produces results consistent with the logical target state for every accepted shot (the target state is not uniquely identified by $X$-basis measurement because fifteen qubits are prepared in $|0\rangle$), while a mixed erasure- and Pauli-error recovery strategy enabled by the larger code distance increases apparent target-state yield 33$\times$, with 74 \% apparent success rate. Other extensions could further improve the quality of results at higher yield. Delayed-erasure decoding, for example, incorporates possible loss trajectories into decoding and has been shown to improve logical error rates~\cite{baranes2026leveraging}, and incorporation of leakage-detection gadgets can convert a broader set of errors to erasure \cite{chow2024circuit, rines2025demonstration}. Pursuing these and other extensions will benefit from the same joint consideration of encoding, logical operations, and physical execution that made the present experiments accessible.

\section*{Acknowledgments}
BT, DCC, DC, DM, IV, KK, KL, NM, PM, PG, and TT acknowledge support by Wellcome Leap as part of the ‘Quantum Biomarker Algorithms for Multimodal Cancer Data’ research project within the Quantum for Bio (Q4Bio) Program. This material is based upon work supported by the U.S. Department of Energy, Office of Science, Office of Advanced Scientific Computing Research under Award Number DE-SC0025493. The information, data, or work presented herein was funded in part by the Advanced Research Projects Agency-Energy (ARPA-E), U.S. Department of Energy, under Award Number DE-AR0002072. This report was prepared as an account of work sponsored by an agency of the United States Government.  Neither the United States Government nor any agency thereof, nor any of their employees, makes any warranty, express or implied, or assumes any legal liability or responsibility for the accuracy, completeness, or usefulness of any information, apparatus, product, or process disclosed, or represents that its use would not infringe privately owned rights.  Reference herein to any specific commercial product, process, or service by trade name, trademark, manufacturer, or otherwise does not necessarily constitute or imply its endorsement, recommendation, or favoring by the United States Government or any agency thereof.  The views and opinions of authors expressed herein do not necessarily state or reflect those of the United States Government or any agency thereof.

AI tools were used to assist in the drafting of this manuscript. The double-CZ gate identity was discovered with the assistance of GPT-5.6 Sol.

\appendix
\section{Logical gates in the $\code$ code}\label{app:smallest_colorcode_details}
\label{app: Additional details}
The logical gates listed in the main text can be understood by writing
the encoded computational-basis states in terms of linear Boolean
functions on the cube. For $a,b,c\in\mathbb{F}_2$, define
\begin{align}
f_{abc}(x,y,z)=ax\oplus by\oplus cz.
\end{align}
The corresponding encoded state is
\begin{align}
\lvert abc\rangle_L
  =\frac{1}{\sqrt{2}}
   \left(
     \lvert f_{abc}\rangle+
     \lvert f_{abc}\oplus\mathbf{1}\rangle
   \right),
\label{eq:cube-encoded-basis}
\end{align}
where $\mathbf{1}$ denotes the all-one bit string on the eight vertices.
The two terms in Eq.~\eqref{eq:cube-encoded-basis} are paired by the
weight-eight $X$ stabilizer.

\subsection{Transversal CCZ}

Consider the bipartite decomposition of the cube according to the
parity $x+y+z$. Applying $T$ on the even-parity vertices and
$T^\dagger$ on the odd-parity vertices gives
\begin{align}
U_{\mathrm{tr}}
  =\bigotimes_{(x,y,z)\in\mathbb{F}_2^3}
    T_{(x,y,z)}^{\,(-1)^{x+y+z}}.
\end{align}
For a computational-basis string $f$, the accumulated phase is
determined by the signed weight
\begin{align}
W(f)
  =\sum_{(x,y,z)\in\mathbb{F}_2^3}
    (-1)^{x+y+z}f(x,y,z),
\end{align}
so that
\begin{align}
U_{\mathrm{tr}}\lvert f\rangle
  =e^{i\pi W(f)/4}\lvert f\rangle.
\end{align}
Because the cube has equally many even- and odd-parity vertices,
\begin{align}
\sum_{(x,y,z)\in\mathbb{F}_2^3}(-1)^{x+y+z}=0.
\end{align}
Consequently, $W(f\oplus\mathbf{1})=-W(f)$.

For the linear functions $f_{abc}$, the signed weight vanishes unless
$a=b=c=1$. Indeed,
\begin{align}
W(f_{abc})=0
\qquad\text{for}\qquad
(a,b,c)\neq(1,1,1),
\end{align}
whereas $f_{111}=x\oplus y\oplus z$ is one precisely on the four
odd-parity vertices, giving
\begin{align}
W(f_{111})=-4.
\end{align}
The complementary string has signed weight $+4$, so both components of
$\lvert111\rangle_L$ acquire the same phase $-1$. All other encoded
basis states acquire phase $+1$. Therefore,
\begin{align}
U_{\mathrm{tr}}\lvert abc\rangle_L
  =(-1)^{abc}\lvert abc\rangle_L,
\end{align}
which is exactly the action of
$\overline{\operatorname{CCZ}}_{012}$.

This construction arises from the bipartition of the cube: the
alternating choice of $T$ and $T^\dagger$ cancels the phases associated
with all Boolean terms of degree less than three, while retaining the
cubic phase $(-1)^{abc}$.

\subsection{Pairwise logical CZ gates}

The pairwise logical CZ gates arise similarly by restricting signed
single-qubit $S$ gates to appropriate faces of the cube. The three
physical circuits are
\begin{align}
U_{01}&=S_0^\dagger S_2 S_4 S_6^\dagger,\\
U_{02}&=S_0^\dagger S_1 S_4 S_5^\dagger,\\
U_{12}&=S_0^\dagger S_1 S_2 S_3^\dagger.
\end{align}
Evaluating their phases on the encoded states in
Eq.~\eqref{eq:cube-encoded-basis} gives
\begin{align}
U_{01}\lvert abc\rangle_L
  &=(-1)^{ab}\lvert abc\rangle_L~,\\
U_{02}\lvert abc\rangle_L
  &=(-1)^{ac}\lvert abc\rangle_L~,\\
U_{12}\lvert abc\rangle_L
  &=(-1)^{bc}\lvert abc\rangle_L~.
\end{align}
Thus,
\begin{align}
U_{01}&=\overline{\operatorname{CZ}}_{01}~,\\
U_{02}&=\overline{\operatorname{CZ}}_{02}~,\\
U_{12}&=\overline{\operatorname{CZ}}_{12}
\end{align}
on the codespace.

The same result can be verified through conjugation of the logical
Pauli operators. For $\{i,j,k\}=\{0,1,2\}$,
$\overline{\operatorname{CZ}}_{ij}$ leaves every logical $Z$ operator
invariant and acts as
\begin{align}
\overline X_i
  &\longmapsto \overline X_i\overline Z_j,\\
\overline X_j
  &\longmapsto \overline Z_i\overline X_j,\\
\overline X_k
  &\longmapsto \overline X_k.
\end{align}
These are precisely the defining Pauli conjugation relations of a
controlled-$Z$ gate between logical qubits $i$ and $j$.

\section{State preparation of 30 logical qubits under $\llbracket16,6,4\rrbracket$ blocks}
\label{app:tesseract}

\subsection{Code and stabilizer checks}

The $[[16,6,4]]$ \textit{tesseract} code is a self-dual 4D color code closely related to the $[[8,3,2]]$ code of the main text. We use the shorthand $\mathcal{C}_{16}$ and $\mathcal{C}_8$ to denote the two codes, respectively. Here, we summarize their relationship and reinterpret our state-preparation results under the $\mathcal{C}_{16}$ encoding. Its increased distance, $d=4$, permits correction of any single unlocated Pauli error and recovery from a larger set of erasure patterns. For the available terminal $X$-basis measurements, this provides additional options for decoding and recovering samples. We then continue to explore the tradeoff between retained-shot yield and logical $X$-outcome agreement under different postselection policies.

A tesseract is a four-dimensional hypercube with sixteen vertices and eight cubic cells. We associate a physical qubit with each vertex. Additionally, we identify two disjoint cells, labeled $A$ and $B$, with two $\mathcal{C}_8$ blocks. Within each cell, vertices are numbered as in \cref{sec:code details}, with matching indices assigned to vertices joined by an edge between the cells. Each cubic cell supports both an $X$-type and a $Z$-type weight-eight stabilizer. For each check type, five of the eight cell checks are independent.

\begin{figure}[!b]
\centering
\includegraphics[width=\columnwidth]{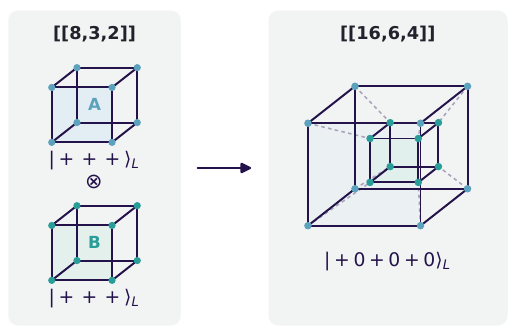}
\caption{Two $[[8,3,2]]$ blocks in $\lvert+++\rangle_L$ represent one $[[16,6,4]]$ block in $\lvert+0+0+0\rangle_L$. Blue and teal vertices identify the two original blocks. The arrow denotes a change of code interpretation; the tesseract edges describe code geometry, not additional gates or atom motion.}
\label{fig:tesseract-geometry}
\end{figure}

We specify operator supports using binary matrices: a $1$ denotes the indicated Pauli acting on that qubit, and a dot denotes identity. The rows of the parity-check matrix $H_X$ specify a set of independent $X$-type stabilizer generators
\begingroup
\setlength{\arraycolsep}{1pt}
\begin{equation*}
H_X =
\begin{pNiceArray}{*{8}{c}|*{8}{c}}[first-row,code-for-first-row=\scriptstyle]
A_0 & A_1 & A_2 & A_3 & A_4 & A_5 & A_6 & A_7 & B_0 & B_1 & B_2 & B_3 & B_4 & B_5 & B_6 & B_7 \\
1 & 1 & 1 & 1 & 1 & 1 & 1 & 1 & \cdot & \cdot & \cdot & \cdot & \cdot & \cdot & \cdot & \cdot \\
\cdot & \cdot & \cdot & \cdot & \cdot & \cdot & \cdot & \cdot & 1 & 1 & 1 & 1 & 1 & 1 & 1 & 1 \\
1 & 1 & 1 & 1 & \cdot & \cdot & \cdot & \cdot & 1 & 1 & 1 & 1 & \cdot & \cdot & \cdot & \cdot \\
1 & 1 & \cdot & \cdot & 1 & 1 & \cdot & \cdot & 1 & 1 & \cdot & \cdot & 1 & 1 & \cdot & \cdot \\
1 & \cdot & 1 & \cdot & 1 & \cdot & 1 & \cdot & 1 & \cdot & 1 & \cdot & 1 & \cdot & 1 & \cdot
\end{pNiceArray}
\end{equation*}
\endgroup
\noindent and from self-duality, we choose $H_Z=H_X$. Five independent generators each for Pauli-$X$ and $Z$ provide the $n-k=10$ constraints defining the codespace. The first two rows of $H_X$ are exactly the $S_X$ checks on the original $\mathcal{C}_8$ blocks $A$ and $B$; the same rows of $H_Z$ are the $S_{Z,0}$ checks. The additional $X$ checks effectively test agreement between the logical $X$ outcomes of the two $\mathcal{C}_8$ blocks.

Maintaining this column ordering, we choose logical $X$ operators with supports given by the rows of $L_X$, ordered by logical-qubit index $0,\ldots,5$
\begingroup
\setlength{\arraycolsep}{4pt}
\begin{equation*}
L_X =
\begin{pNiceArray}{*{8}{c}|*{8}{c}}
1 & 1 & 1 & 1 & \cdot & \cdot & \cdot & \cdot & \cdot & \cdot & \cdot & \cdot & \cdot & \cdot & \cdot & \cdot \\
1 & \cdot & \cdot & \cdot & 1 & \cdot & \cdot & \cdot & 1 & \cdot & \cdot & \cdot & 1 & \cdot & \cdot & \cdot \\
1 & 1 & \cdot & \cdot & 1 & 1 & \cdot & \cdot & \cdot & \cdot & \cdot & \cdot & \cdot & \cdot & \cdot & \cdot \\
1 & \cdot & 1 & \cdot & \cdot & \cdot & \cdot & \cdot & 1 & \cdot & 1 & \cdot & \cdot & \cdot & \cdot & \cdot \\
1 & \cdot & 1 & \cdot & 1 & \cdot & 1 & \cdot & \cdot & \cdot & \cdot & \cdot & \cdot & \cdot & \cdot & \cdot \\
1 & 1 & \cdot & \cdot & \cdot & \cdot & \cdot & \cdot & 1 & 1 & \cdot & \cdot & \cdot & \cdot & \cdot & \cdot
\end{pNiceArray}
\end{equation*}
\endgroup
All six representatives have weight four and are supported on square faces of the tesseract. The matrix $L_Z$ is obtained by exchanging the rows associated with logical indices $0\leftrightarrow1$, $2\leftrightarrow3$, and $4\leftrightarrow5$. This choice ensures the required commutation relations, $[\overline{X}_i,\overline{Z}_j]=-2i\delta_{ij}\overline{Y}_i$.

To make the relationship between the encodings explicit, we temporarily distinguish their operators by superscripts
\begin{equation}
\begin{aligned}
\overline{X}^{(16)}_{2i} &= \overline{X}^{(8,A)}_i, \\
\overline{Z}^{(16)}_{2i+1} &= S^{(8,A)}_{Z,i+1}, \qquad i=0,1,2.
\end{aligned}
\label{eq:tesseract-code-relation}
\end{equation}
\noindent The even-indexed logical $\overline{X}$ operators are inherited directly from block $A$. The odd-indexed logical $\overline{Z}$ operators were stabilizers of $A$ under $C_8$ encoding, meaning the corresponding logical qubits in $\mathcal{C}_{16}$ are fixed to $|0\rangle$. Therefore, the ideal $\mathcal{C}_{16}$ state prepared by the $\mathcal{C}_8$ state-preparation circuit of the main text is exactly known:
\begin{equation}
|+++\rangle_{8,A}\otimes|+++\rangle_{8,B}=|+0+0+0\rangle_{16},
\label{eq:tesseract-state-identification}
\end{equation}
\noindent with subscripts denoting the encoding and subset, in agreement with~\cite{reichardt2024logical}. Across this logical equality, the underlying physical state is identical, meaning our measurements are directly interpretable for either encoding.

Our physical $X$-basis measurement records allow us to evaluate the five $X$-type stabilizer checks and all six logical $X$ operators. The stabilizer syndrome can be used for postselection or as input to a decoder. For $i=0,1,2$, the even-indexed operators $\overline{X}_{2i}$ test agreement with the intended logical $|+\rangle$ states. The odd-indexed operators $\overline{X}_{2i+1}$ instead have uniformly random outcomes on the target state; the corresponding target conditions $\overline{Z}_{2i+1}=+1$ are inaccessible. The following analysis therefore scores agreement on the three even-indexed logical qubits per block. Uniformity of the odd-indexed logical $X$ outcomes provides an additional consistency check, but cannot verify their intended logical $|0\rangle$ states.

\subsection{Classical readout-processing policies}

During post-processing with erasure recovery, we use the $X$-stabilizer checks to reconstruct missing measurements and infer physical $Z$-error corrections. We retain a sample only if a unique reconstruction consistent with all five checks exists within the chosen policy. As before, readout identifies atom loss, providing the locations of erased measurements. We denote the number of detected atom losses by $w_L$ and the number of physical $Y$ or $Z$ errors on surviving atoms (i.e. Pauli errors which can impact $X$-basis readout) by $w_Z$.

The $\mathcal{C}_{16}$ code provides greater redundancy than $\mathcal{C}_8$ for this readout, allowing recovery from a broader class of errors. For example, the columns of $H_X$ are distinct and nonzero, so in an intact block a single physical $Z$ error can be uniquely located from its $X$ syndrome. Likewise, up to three erasures can be recovered in the absence of additional $Z$ errors: among the cubic-cell checks, there is always one containing exactly one of the remaining erasures. Applying the single-erasure reconstruction of~\cref{eq:recovery} to that cell and repeating the procedure reconstructs the full measurement record. By comparison, the single $X$ check of $\mathcal{C}_8$ permits recovery of one erasure and cannot locate a physical $Z$ error.

We consider four postselection policies, applied on a per-block basis. In each policy, acceptance requires that the reconstructed record satisfy all five $X$ checks, including those involving erased sites:
\begin{enumerate}
\setlength{\itemsep}{2pt}
\item \textbf{Strict (L0Z0).} Require an intact block and a trivial $X$-stabilizer syndrome.
\item \textbf{Loss-only (L3Z0).} Permit up to three atom losses. Accept only if the erased measurements can be reconstructed consistently with all five checks without a $Z$-error correction.
\item \textbf{Stabilizer-only (L0Z1).} Require an intact block. Accept a trivial syndrome, or correct a syndrome consistent with a single physical $Z$ error; otherwise reject.
\item \textbf{Mixed Recovery (L3Z0 + L1Z1).} Permit up to three losses without $Z$-error correction, or up to one loss together with correction of at most one physical $Z$ error. Accept only if a reconstruction consistent with all five checks exists.
\end{enumerate}

\noindent These recovery limits obey $2w_Z+w_L\leq3$. Within these limits, a consistent reconstruction is unique if it exists. Recovery is guaranteed when the actual errors satisfy the chosen policy's limits, and higher-weight errors can still lead to incorrect reconstruction.

\subsection{Re-analysis of State Preparation Data}
\begin{figure}[t]
 \centering
 \includegraphics[width=\linewidth]
   {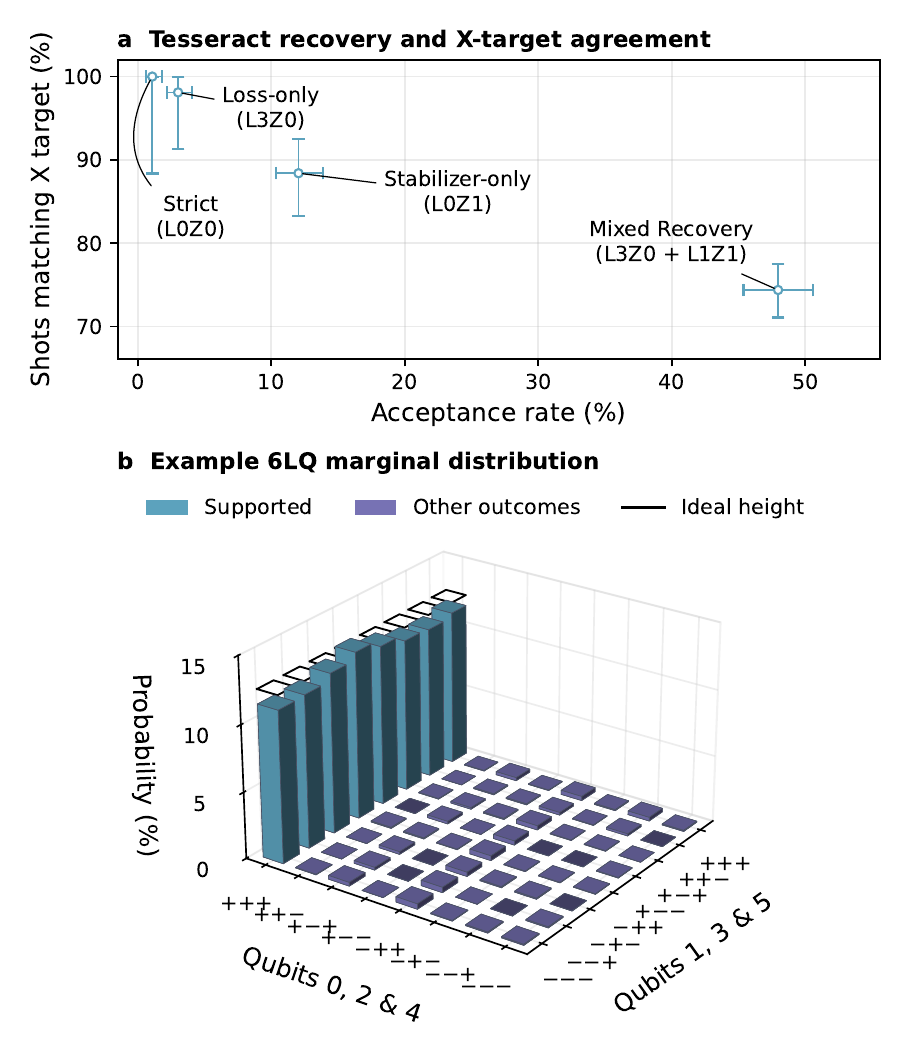}

 \caption{$[[16,6,4]]$ state-preparation results with target state
 $|+0+0+0\rangle_L^{\otimes 5}$.
 (a) Tradeoff between postselection rate and prepared state quality, expressed as adherence to the 15 measured target conditions accessible with $X$-basis measurements, $Q_X$, induced by the choice of postselection policy. The policies which attempt reconstruction on broader error classes exhibit higher acceptance rates at the cost of reduced $Q_X$. (b) Full 6LQ state-reconstruction on a representative patch, $(1,2)$, under the mixed recovery process.  Even qubits show population concentration on $|+++\rangle_{0,2,4}$, echoing the high target agreement above. Odd qubits exhibit near-uniform distribution over $X$-basis states, consistent with projection of the ideal $|000\rangle_{1,3,5}$.}
 \label{fig:tesseract-results}
\end{figure}

We apply these post-processing policies to the same $N_{\rm raw}=5{,}223$ state-preparation shots measured in the $X$ basis, pairing the $\mathcal{C}_8$ blocks of the main text as $(1,2),(3,4),\ldots,(9,10)$ to form five $\mathcal{C}_{16}$ blocks. The policies describe handling of a single block, but we require simultaneous acceptance of all five blocks in the results below, denoting the number of retained shots by $N_{\rm acc}$.

To assess agreement with the target, we use the marginal distribution of the even-indexed logical $X$ outcomes, corresponding to tracing out the odd-indexed logical qubits. The reduced target state on qubits $0,2,4$ is $|+++\rangle$, so we count a retained shot as on-target when $\overline{X}_0=\overline{X}_2=\overline{X}_4=+1$ in every block. $K_X$ counts shots satisfying all fifteen measured target conditions, and $Q_X=K_X/N_{\rm acc}$ is their fraction among retained shots. Under this metric, an erroneous reconstruction on any of the five blocks is counted as a global failure. These conditions do not test the complementary logical $Z$ observables or establish the full prepared-state fidelity.

\begin{table}[h]
\centering
\small
\setlength{\tabcolsep}{4pt}
\begin{tabular}{lrrr}
\hline\hline
Policy & $N_{\rm acc}$ & $K_X$ & $Q_X$ \\
\hline
Strict & 57 & 57 & 100.00\% \\
Loss-only & 158 & 155 & 98.10\% \\
Stabilizer-only & 629 & 556 & 88.39\% \\
Mixed Recovery & 2,505 & 1,863 & 74.37\% \\
\hline\hline
\end{tabular}
\caption{Whole-shot $X$-readout results for five $[[16,6,4]]$ blocks, from the same $5{,}223$ state-preparation shots. $N_{\rm acc}$ is the number of shots accepted by all five blocks; $K_X$ is the subset also giving all fifteen target logical $X$ outcomes. Their fraction among retained shots is $Q_X=K_X/N_{\rm acc}$.}
\label{tab:tesseract-whole-shot}
\end{table}

\cref{tab:tesseract-whole-shot} and \cref{fig:tesseract-results}(a) show the tradeoff between retaining more shots and maintaining a high fraction matching the measured logical $X$ target. Mixed Recovery provides a 33-fold increase in $K_X$ relative to Strict postselection, while reducing the on-target fraction from $100\%$ to $74.4\%$. Under an independent-and-identically-distributed assumption, $Q_X^{1/15}$ estimates that per-logical-qubit agreement probability. The resulting estimates are $100.0\%$ for Strict (all 57 accepted shots matched), $99.9\%$ for Loss-only, $99.2\%$ for Stabilizer-only, and $98.0\%$ for Mixed Recovery.

Additionally, to complement the target condition metrics, which neglect the state of odd-indexed qubits, we inspect the full six qubit reconstruction. \Cref{fig:tesseract-results}(b) displays the reconstruction on a representative block under Mixed Recovery, the most permissive correction condition. Indeed, the nearly-uniform distribution over $X$-basis states observed on the marginal distribution on the odd qubits is consistent with the projection of the ideal $|000\rangle_{1,3,5}$.

\section{Four physical CZs realize a logical double CZ}
\label{app:gate}
The double-CZ primitive allows us a different routine to create interblock logic with half the gates required in a fully transversal CNOT. It is, in essence, a compilation trick which allows the elimination of several physical gates by realizing hidden inverses in the naive implementation. While the operation is technically encompassed in the standard gateset, the potential upside of gate depth reduction merits a specific callout. 

This appendix gives a self-contained algebraic construction in a declared code convention. It is independent of the physical site labels in a particular hardware run. We use the definitions of the stabilizers and logical operators presented in \cref{sec:Encoding and measured checks}.

For two blocks $A$ and $B$, consider the gate formed by pairing qubit $j$ in $A$ and qubit $j$ in $B$ with a CZ gate for $j \in [0,1,2,3]$:
\begin{equation}
U_F=\prod_{j=0}^{3}\CZ_{A_jB_j}.
\end{equation}
Looking at the action of $U_F$ on the stabilizer group, every $Z$-type stabilizer is unchanged and conjugation takes $S_X^A$ to $S_X^A S_{Z,1}^B$, and vice versa. Therefore $U_F$ preserves the full two-block codespace and is a valid logical operation. $U_F$ commutes with the $Z$ logical operators meaning the action is manifestly trivial while the action on logical $X$ operators is
\begin{align}
\bar X_0^A&\mapsto\bar X_0^A S_{Z,1}^B,\\
\bar X_1^A&\mapsto\bar X_1^A\bar Z_2^B,\\
\bar X_2^A&\mapsto\bar X_2^A\bar Z_1^B,
\end{align}
with symmetric transformations for $B$. From this it follows that
\begin{equation}
U_F\big|_{\mathcal C_A\otimes\mathcal C_B}
=\overline{\CZ}_{A_1B_2}\,\overline{\CZ}_{A_2B_1},
\label{eq:doublecz}
\end{equation}
up to a global phase. Note that this logical gate is transversal, as each physical $CZ$ gate only touches one qubit per block, and therefore fault tolerant.

The complementary pairing, pair qubit $j$ in $A$ and qubit $j$ in $B$ for $j \in [4,5,6,7]$, gives the same logical action.
Other cross block pairing produce distinct logical CZ pairs: $j \in [0,2,4,6]$ or $j \in [1,3,5,7]$ correspond to $\overline{\CZ}_{A_0B_1}\,\overline{\CZ}_{A_1B_0}$, while $j \in [0,1,4,5]$ or $j \in [2,3,6,7]$ correspond to $\overline{\CZ}_{A_0B_2}\,\overline{\CZ}_{A_2B_0}$. Any combination of these logical pairs, e.g $\overline{\CZ}_{A_0B_1}\,\overline{\CZ}_{A_1B_0} \overline{\CZ}_{A_1B_2}\,\overline{\CZ}_{A_2B_1}$, can also be executed using no more than four physical entangling operations.

We note the logical gates $\overline{\CZ}_{A_iB_j}\,\overline{\CZ}_{A_jB_i}$ can be derived from existing transversal gates on the $\code$ code.
For example, consider the following equivalent circuits for the logical gate $\overline{\CZ}_{A_0B_1}\,\overline{\CZ}_{A_1B_0}$:

\begin{equation}
\begin{quantikz}[column sep=3mm, row sep={6mm,between origins}]
\qw & \ctrl{4} & \qw      & \qw \\
\qw & \qw      & \ctrl{2} & \qw \\
\qw & \qw      & \qw      & \qw \\
\qw & \qw      & \control\qw & \qw \\
\qw & \control\qw & \qw      & \qw \\
\qw & \qw      & \qw      & \qw
\end{quantikz}
=
\begin{quantikz}[column sep=3mm, row sep={6mm,between origins}]
\qw & \ctrl{3} & \qw      & \qw      & \qw         & \ctrl{3} & \qw      & \qw      & \ctrl{1} & \qw \\
\qw & \qw      & \ctrl{3} & \qw      & \qw         & \qw      & \ctrl{3} & \qw      & \control\qw & \qw \\
\qw & \qw      & \qw      & \ctrl{3} & \qw         & \qw      & \qw      & \ctrl{3} & \qw      & \qw \\
\qw & \targ{}  & \qw      & \qw      & \ctrl{1}    & \targ{}  & \qw      & \qw      & \ctrl{1} & \qw \\
\qw & \qw      & \targ{}  & \qw      & \control\qw & \qw      & \targ{}  & \qw      & \control\qw & \qw \\
\qw & \qw      & \qw      & \targ{}  & \qw         & \qw      & \qw      & \targ{}  & \qw      & \qw
\end{quantikz}
\end{equation}

We can implement the right hand side via transversal inter-patch CXs and intra-patch CZs in the $\code$ code. In doing so, we find that four of the eight pairs of CXs trivially cancel one another, while the remaining CX pairs and Z rotations (from the transversal CZs) are equivalent to four CZ operations (up to stabilizer operations).

\section{Identities}\label{app:identities}
Here we provide identities for commutation of CNOT gates through Z, CZ, and CCZ gates. The blue gates indicate the addition of extra gates after pushing the CNOT to the left.

\begin{figure}[h]
\centering
\[
\begin{array}{c}

\begin{quantikz}[column sep=3mm, row sep={6mm,between origins}]
\qw & \qw & \ctrl{1} & \qw \\
\qw & \gate{Z} & \targ{} & \qw
\end{quantikz}
=
\begin{quantikz}[column sep=3mm, row sep={6mm,between origins}]
\qw & \ctrl{1} & \gate[style={draw=blue}, label style={text=blue}]{Z} & \qw \\
\qw & \targ{}  & \gate{Z}                                             & \qw
\end{quantikz}

\\ \noalign{\vskip 2.6em}

\begin{quantikz}[column sep=3mm, row sep={6mm,between origins}]
\qw & \ctrl{1} & \ctrl{1} & \qw \\
\qw & \ctrl{-1} & \targ{} & \qw
\end{quantikz}
=
\begin{quantikz}[column sep=3mm, row sep={6mm,between origins}]
\qw & \ctrl{1} & \ctrl{1} & \gate[style={draw=blue}, label style={text=blue}]{Z} & \qw \\
\qw & \targ{}  & \ctrl{-1}& \qw                                                      & \qw
\end{quantikz}

\\ \noalign{\vskip 2.6em}

\begin{quantikz}[column sep=3mm, row sep={6mm,between origins}]
\qw & \qw       & \ctrl{1} & \qw \\
\qw & \ctrl{1}  & \targ{}  & \qw \\
\qw & \ctrl{-1} & \qw      & \qw 
\end{quantikz}
=
\begin{quantikz}[column sep=3mm, row sep={6mm,between origins}]
\qw & \ctrl{1} & \qw
   & \ctrl[wire style={blue}, style={draw=blue, fill=blue}]{2} & \qw \\
\qw & \targ{}  & \ctrl{1}
   & \qw                                                        & \qw \\
\qw & \qw      & \ctrl{-1}
   & \ctrl[wire style={blue}, style={draw=blue, fill=blue}]{-2} & \qw
\end{quantikz}

\\ \noalign{\vskip 2.6em}

\begin{quantikz}[column sep=3mm, row sep={6mm,between origins}]
\qw & \qw      & \ctrl{1} & \qw \\
\qw & \ctrl{2} & \targ{}  & \qw \\
\qw & \ctrl{1} & \qw      & \qw \\
\qw & \ctrl{-1}& \qw      & \qw
\end{quantikz}
=
\begin{quantikz}[column sep=3mm, row sep={6mm,between origins}]
\qw & \ctrl{1} & \qw
   & \ctrl[wire style={blue}, style={draw=blue, fill=blue}]{3} & \qw \\
\qw & \targ{}  & \ctrl{2} & \qw                              & \qw \\
\qw & \qw      & \ctrl{1}
   & \ctrl[wire style={blue}, style={draw=blue, fill=blue}]{1} & \qw \\
\qw & \qw      & \ctrl{-2}
   & \ctrl[wire style={blue}, style={draw=blue, fill=blue}]{-1} & \qw
\end{quantikz}

\\ \noalign{\vskip 2.6em}

\begin{quantikz}[column sep=3mm, row sep={6mm,between origins}]
\qw & \ctrl{2}  & \ctrl{1} & \qw \\
\qw & \ctrl{1}  & \targ{}  & \qw \\
\qw & \ctrl{-2} & \qw      & \qw
\end{quantikz}
=
\begin{quantikz}[column sep=3mm, row sep={6mm,between origins}]
\qw & \ctrl{1} & \ctrl{1} & \ctrl[wire style={blue}, style={draw=blue, fill=blue}]{2} & \qw \\
\qw & \targ{} & \ctrl{1} & \qw                                                   & \qw \\
\qw & \qw & \ctrl{-2} & \ctrl[wire style={blue}, style={draw=blue, fill=blue}]{-2} & \qw
\end{quantikz}

\end{array}
\]
\end{figure}

\section{Classical IQP objective evaluation}
\label{app:iqp-expectation}
In the case of a degree-3 discrete IQP quantum circuit (i.e., an IQP circuit with diagonal gates consisting of only $Z$, $CZ$, and $CCZ$) and a QUBO Hamiltonian, $H_{\text{QUBO}}$, (i.e., containing Pauli strings of the form $Z_i$ and $Z_iZ_j$), one can compute the expectation values as a Clifford evaluation. Without loss of generality, it suffices to ignore the explicit effect of any $CX$ gates included in the IQP circuit by instead computing the expectation value with respect to a different, but equivalent, IQP circuit (via the circuit identities in Sec.~\ref{app:identities}).

Supposing that a given parameter instance (i.e., equating to, say, $G$ selected diagonal gates) of the IQP circuit state is $\ket{\psi_{f}}=H^{\otimes n}\mathcal{D}_{f}\ket{+}^{\otimes n}$, (where $\mathcal{D}_f = \prod_{k}^{G}D_{k}$ for $D_k \in \{Z, CZ, CCZ\}$ with $D_k$ implicitly assumed to act on $n$ qubits via a suppressed tensor product of identity gates on inactive qubits), computing $\langle H_{\text{QUBO}} \rangle_{\psi_f}$ can be obtained by the sum of the expectation values of the individual one- and two-body terms $\langle Z_i \rangle_{\psi_f}$ and $\langle Z_iZ_j \rangle_{\psi_f}$ respectively composing $H_{\text{QUBO}}$. Consider then an arbitrary two-body expectation value:
\begin{align} 
\langle Z_iZ_j \rangle_{\psi_f} &= \bra{+}^{\otimes n}\mathcal{D}_f^\dagger H^{\otimes n} Z_iZ_j H^{\otimes n}\mathcal{D}_f\ket{+}^{\otimes n} \\ &\equiv \bra{+}^{\otimes n}\mathcal{D}_f^\dagger\ket{\phi}
\end{align}
Using $ZH = HX$ on the $i$-th and $j$-th Hadamards, removes $H^{\otimes n}$ operations on $\ket{\phi}$:
\begin{equation}
    \ket{\phi} = X_iX_j\mathcal{D}_f\ket{+}^{\otimes n} = X_iX_j\big(\prod_{k}^{G}D_{k}\big)\ket{+}^{\otimes n}
\end{equation}
Now, one can commute the $X_i$ and $X_j$ gates past each $D_k$ and absorb them into the $\ket{+}^{\otimes n}$ (since it is a +1 eigenstate). However, such a commutation would result in other byproduct gates, $B_k$, if a given $D_k$ actively involves qubit $i$ or $j$. In particular, for $D_k \in \{Z, CZ, CCZ\}$, the exact byproducts consist of:

\begin{enumerate}
    \item A sign flip (i.e., $e^{i\pi}$ factor) from $X_iX_jZ_i = -Z_iX_iX_j$ 
    \item A single $Z_a$ gate from $X_iX_jCZ_{ia} = CZ_{ia}Z_{a}X_iX_j$ (for $a \ne j$) 
    \item A dual $Z_iZ_j$ and sign flip from $X_iX_jCZ_{ij} = -CZ_{ij}Z_{i}Z_{j}X_iX_j$
    \item A $CZ_{ab}$ gate from $X_iX_jCCZ_{iab} = CCZ_{iab}CZ_{ab}X_iX_j$ (for $j \notin \{a,b\}$)
    \item Or a $Z$ and $CZ$ product from $X_iX_jCCZ_{ijk} = CCZ_{ijk}Z_kCZ_{ik}CZ_{jk}X_iX_j$. 
\end{enumerate}

Thus, we have a diagonal set of Clifford gates $B_l \in \{Ie^{i\pi m},  Z, CZ\}$ (for $m \in \mathbb{Z}$ to indicate the effective sign) which all commute with any given $D_k$ and can hence be grouped as such:
\begin{align}
    \ket{\phi} &= D_1 D_2 B_1 \cdots D_k \cdots B_l\ket{+}^{\otimes ^n} \\
    &= \big(\prod_{k}^{G}D_{k}\big)\big(\prod_{l}^{G'}B_{l}\big)\ket{+}^{\otimes ^n} 
\end{align}
Therefore, the original expectation value reduces to a purely Clifford expectation:
\begin{align} 
\langle Z_iZ_j \rangle_{\psi_f} &= \bra{+}^{\otimes n}\mathcal{D}_f^\dagger \big(\prod_{k}^{G}D_{k}\big)\big(\prod_{l}^{G'}B_{l}\big)\ket{+}^{\otimes ^n} \\
&= \bra{+}^{\otimes n}\big(\prod_{l}^{G'}B_{l}\big)\ket{+}^{\otimes ^n}
\end{align}
which can be computed efficiently classically using stabilizer methods. The argument is the same for the one-body $\langle Z_i \rangle_{\psi_f}$ expectation values as well, allowing for a purely classical evaluation of $H_{\text{QUBO}}$. 

\section{Mortgage pooling instance data}
\label{app:qubo}
For the mortgage pooling problem described in Sec.~\ref{sec:application}, we considered a concrete instance with 9 mortgages and 3 pools, which is formulated as a QUBO problem and experimentally solved. Specifically, the selected instance has balances, $b_i$,
\begin{equation*}
(215,147,177,137,115,122,90,148,102),
\end{equation*}
and base payoffs, $\pi_{i}$,
\begin{equation*}
(10.99,11.12,8.24,13.74,18.57,17.42,8.63,9.49,10.02).
\end{equation*}
The adjusted payoff is $\pi_{ij}=\pi_i+0.1j$ for a given pool, $j$. The capacities, $C_j$, are $(430,428,410)$, minimum fills, $F_j$ are given by $(237,235,226)$, with the maximum allowed balance difference, $\Delta=146$. We note that all units are synthetic and should not be labeled as production loan values.

The mapping of the binary variables in the QUBO to logical qubits, $q$, is given by the following variable order map:
\begin{equation}
q(x_{ij})=3(i-1)+(j-1),\quad q(y_j)=27+(j-1).
\end{equation}

\section{Hardware Implementation}
\subsection{Mid-Circuit Reconfiguration}
\label{app:mcr}
\begin{figure*}[t!]
\IfFileExists{figures/Full_2CZ_Gates_Moves_V1.pdf}{\includegraphics[width=\textwidth]{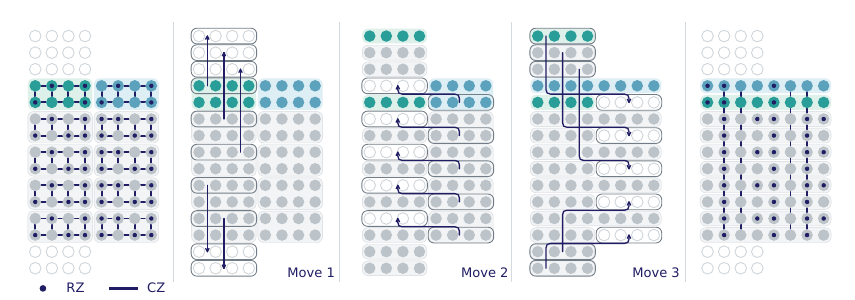}}{\placeholder{2.2in}{Full motion/gate summary}}
\caption{Full gate/motion sequence for the double-CZ circuit.  Two example $\code$ code blocks are highlighted in blue and green. Arrows indicate atom start/end positions, but not exact trajectories.  Locations of all $R_Z$ and CZ gates are shown, but not the gate angles or sequential ordering. Global rotation gates are also not shown.}
\label{fig:motion_illustration}
\end{figure*}

As described in the main text, the transition from logical state preparation to inter-patch operations in the \ac{dcz} circuit requires the array reconfiguration shown in \cref{fig:motion_illustration}. Mobile tweezers are generated by a crossed pair of acousto-optic deflectors (AODs), with orthogonal deflection axes aligned to the static array. The selected AOD frequencies generate a Cartesian product of rows and columns, though individual intersections within that array cannot be independently de-selected. The selected array can be translated, stretched, or compressed, provided the ordering of its rows and columns is preserved. We additionally require destination sites to be unoccupied before releasing transported atoms. Collisions with atoms in static traps are avoided by decomposing moves into horizontal and vertical translations routed through interstitial lanes between the static tweezer sites.

Given these constraints, the required reconfiguration is implemented as a sequence of three collective moves. The transport procedure is similar to~\cite{rines2025demonstration}, with 20 atoms moved simultaneously. Transport trajectories were optimized using heating measurements obtained from release–recapture thermometry or temperatures inferred from Rydberg dephasing of the ground-Rydberg qubit. These measurements are sensitive to motional excitation that does not immediately cause atom loss but can degrade subsequent transport and Rydberg-gate performance. Prioritizing low-heating rather than low-loss leads to longer transfer durations within the parameter range explored. One-dimensional-displacement trajectories follow a cubic spline in time, and durations scale as the square root of displacement, guided by a forced-harmonic-oscillator model~\cite{carruthers1965coherent}. A representative displacement covering $24~\mu\text{m}$, or four lattice spacings, takes approximately $1.1~\text{ms}$, while the full sequence takes approximately $12~\text{ms}$, including transfer overhead. At these distances, a substantial fraction of the sequence duration is devoted to that overhead, namely, adiabatic tweezer-intensity ramps and the careful splitting and merging of static and mobile trapping potentials at the ends of every move.

Low-heating transfer also requires precise spatial overlap of the static and mobile tweezer foci during handoff. Axial alignment is particularly important due to the relatively looser confinement along that direction and the outsized impact of axial temperature on Rydberg gate performance. We optimize SLM tweezer positioning by maximizing an atom-based signal arising from the vector light shift induced by an attenuated mobile tweezer. Additionally, the multitone AOD drives are initialized using Newman-type phases~\cite{shibasaki2020analysis} to mitigate intermodulation. Each move is accompanied by several cycles of the XY8 dynamical-decoupling sequence to suppress phase accumulation from time-dependent differential light shifts during transit. Reproducible residual phases are calibrated and compensated using local $R_Z$ rotations.

For the complete three-move sequence, the median per-atom retention probability is $98.8(14)\%$. Taking the cube root gives an equivalent per-move retention of approximately $99.6\%$, although accumulated heating makes the loss probability dependent on transport history. We additionally characterize transport using SPAM-corrected Ramsey measurements, modeling the residual error as a Z rotation with a Gaussian-distributed phase. Under this model, the inferred fidelity of the three-move sequence to the identity-operation had a median of $97.2(4)\%$ for transported atoms and $98.2(2)\%$ for spectator atoms. Parenthetical values are standard deviation across atoms.

\section{Anytime-Valid Confidence Intervals\label{app:stats}}
Because a stopping rule was not committed to before launching data collection, we conservatively provide an anytime-valid 95~\% confidence interval on the underlying NL-XEB fidelity.

We use a score \cite{robbins1970statistical}:
\begin{align}
    R(n,k;p) = (n+1){n\choose k}p^k(1-p)^{n-k}
\end{align}
that has at most a 5\% probability of ever falling below 5\% in a sequence of independent Bernoulli trials with common success probability $p$, of any length $n$, where $k$ is the observed number of successes. Therefore a confidence interval with at least 95\% coverage can be generated from any dataset as the set of probabilities $p'$ for which the score $R(n,k;p')$ is above 5\%. For any fixed underlying success probability $p$, this threshold-crossing bound ensures that, with probability at least 95\%, the intervals generated at every sample size contain $p$, regardless of when or why data collection was halted. An analogous confidence interval for NL-XEB is obtained by appropriately transforming the confidence interval on the underlying success probability. These are not unique constructions of anytime-valid confidence intervals and are not necessarily the narrowest available.

\clearpage
\bibliographystyle{apsrev4-2}
\nocite{nist_binomial_confidence_intervals}
\bibliography{apssamp}

\clearpage
\onecolumngrid
\section*{Disclaimer}

This paper was prepared for informational purposes with contributions from the Global Technology Applied Research center of JPMorgan Chase \& Co. This paper is not a product of the Research Department of JPMorgan Chase \& Co. or its affiliates. Neither JPMorgan Chase \& Co. nor any of its affiliates makes any explicit or implied representation or warranty and none of them accept any liability in connection with this paper, including, without limitation, with respect to the completeness, accuracy, or reliability of the information contained herein and the potential legal, compliance, tax, or accounting effects thereof. This document is not intended as investment research or investment advice, or as a recommendation, offer, or solicitation for the purchase or sale of any security, financial instrument, financial product or service, or to be used in any way for evaluating the merits of participating in any transaction.

\end{document}